%% file: main.tex
\documentclass[11pt]{article}
\usepackage[letterpaper,margin=1in]{geometry}
\usepackage[T1]{fontenc}
\usepackage[utf8]{inputenc}
\usepackage{amsmath,amsthm,mathtools}
\IfFileExists{stix2.sty}{\usepackage{stix2}}{\usepackage{lmodern}\usepackage{amssymb}}
\usepackage{microtype}
\allowdisplaybreaks[2]

\newtheorem{theorem}{Theorem}[section]
\newtheorem{proposition}[theorem]{Proposition}
\newtheorem{corollary}[theorem]{Corollary}

\theoremstyle{remark}
\newtheorem{remark}{Remark}[section]

\usepackage{graphicx}
\graphicspath{{figures/}}
\usepackage{booktabs}
\usepackage{caption}
\usepackage{subcaption}
\usepackage{float}

\usepackage[authoryear,round]{natbib}
\usepackage[colorlinks=true,allcolors=blue]{hyperref}
\usepackage[capitalise,nameinlink]{cleveref}

\newcommand{\BS}{\mathrm{BS}}
\newcommand{\str}{\mathrm{str}}
\newcommand{\hn}{\mathrm{hn}}
\newcommand{\sci}[2]{\ensuremath{#1 \times 10^{#2}}}

\title{Geometric Centering in Generalized Cox--Ross--Rubinstein Trees}
\author{%
  Hsuan-Chi Chen\textsuperscript{a}
  \and
  David D\'avila\textsuperscript{a,b}%
}
\date{November 2026}

\begin{document}

\maketitle
\begin{center}\small
\textsuperscript{a}The James \& Gail Ellis School of Business Leadership, University of New Mexico\\
\textsuperscript{b}Department of Mathematics and Statistics, University of New Mexico
\end{center}

\input{sections/00-abstract}

\input{sections/01-introduction}
\input{sections/02-model}
\input{sections/03-pricing}
\input{sections/04-digitals}
\input{sections/05-numerical}
\input{sections/06-conclusion}
\input{sections/07-statements}

\appendix
\counterwithin*{equation}{section}
\renewcommand{\theequation}{\thesection.\arabic{equation}}
\input{appendices/A-geometry}
\input{appendices/B-central-tail}
\input{appendices/C-coefficients}
\input{appendices/D-relations}

\bibliographystyle{plainnat}
\bibliography{references}

\clearpage
\input{appendices/OA-online-appendix}

\end{document}

%% file: sections/00-abstract.tex
\begin{abstract}
Although European option prices in conventional binomial trees can converge to the Black--Scholes price at first order, their errors may display irregular sawtooth behavior that compromises refinement diagnostics and straightforward extrapolation. We introduce a generalized Cox--Ross--Rubinstein tree that imposes one geometric-center condition (GCRR-GC) for both even and odd period counts. The condition places the strike on the central terminal node for even step counts and at the geometric midpoint of the two central nodes for odd counts. Both phases therefore have the same strict exercise threshold relative to the lower central index. The European call option price then admits an exact stock- and money-market-numeraire tail representation and a phase-wise expansion, where the even- and odd-phase constants need not coincide. However, their difference is explicit, which yields a coefficient-level implementation test and a leading-order phase adjustment. Extending this framework to digital options, we show that the even-phase node at the strike creates a central atom of order $n^{-1/2}$. A half-node convention removes the leading $O(n^{-1/2})$ boundary imbalance and restores $O(n^{-1})$ digital price error in both phases. Numerical results across moneyness, maturity, and volatility cases confirm stable phase-specific errors and the predicted phase gap.
\end{abstract}


%% file: sections/01-introduction.tex
\section{Introduction}\label{sec:intro}

Recombining binomial trees remain important because they combine complete-market replication, transparent risk-neutral valuation, and a computational structure that extends naturally to early exercise. The two-state models of \citet*{cox1979} and \citet{rendleman1979} established this economic logic, while \citet{black1973} and \citet{merton1973} supplied the continuous-time benchmark. For numerical work, however, convergence to the correct limit is not enough. A pricing sequence may have a valid $O(n^{-1})$ error bound and still move irregularly as the number of steps increases. This behavior makes a larger tree an unreliable local refinement, obscures implementation errors, and compromises Richardson-type acceleration, which requires a stable leading error coefficient rather than a merely bounded one.

The difficulty arises where payoff nonsmoothness meets a discrete terminal distribution. A vanilla payoff has a kink at the strike and a digital payoff has a jump. \citet{heston2000} show why such nonsmoothness changes the rate and local structure of discretization errors. In a binomial tree, there is an additional geometric effect: the terminal distribution is atomic, so the strike separates whole terminal atoms rather than a continuous density. \citet{leisen1996} emphasize that the terminal grid migrates as the tree is refined; the fixed strike can lie near a node at one refinement and near the middle of a gap at another. Their histogram and terminal-grid analysis links this changing separation to wavy convergence and motivates placing the strike at the center of the final layer. \citet{widdicks2002} formalize the same practical issue through a normalized distance from the strike to neighboring nodes. \citet{walsh2003} and \citet{diener2004} show at the level of asymptotic error constants that fractional lattice location is not numerical noise: it enters the leading finite-step error and can prevent an ordinary all-$n$ expansion.

The literature controls this interaction in several ways. Payoff smoothing and near-maturity analytic replacement regularize the kink rather than the lattice. Lattice-based methods instead control where the strike falls in the final grid. Some approaches modify the tree structure or period counts, such as probability inversion to center the terminal layer \citep{leisen1996}, flexible trees that place a terminal node on an economically important level \citep{tian1999}, and fixed-distance schemes that maintain a constant normalized strike location \citep{widdicks2002}. Other models focus directly on strike centering, placing it at the geometric average of adjacent terminal nodes \citep{chang2007}, using a stretch parameter to center it among final nodes \citep{chung2007}, or positioning the strike at the geometric midpoint of the two middle terminal nodes to admit smooth asymptotic expansions \citep{joshi2009,joshi2010}. These studies establish that terminal placement is part of the leading pricing error, not a cosmetic choice of tree parameterization.

A particularly close predecessor is GCRR-XPC \citep{chung2007}, which uses the GCRR stretch parameter to place the strike on the central terminal node for even step counts. \citet{joshi2009} instead obtains an odd-step centered tree through a log-drift adjustment and establishes smooth asymptotics. These contributions, together with the probability-inversion approach of \citet{leisen1996}, establish the value of strike centering. Our questions are: can the reciprocal-stretch GCRR family be centered by one rule for both parities, and can the residual even-odd error be quantified precisely enough to guide numerical extrapolation?

We resolve these issues with a parity-free geometric-center condition. Rather than switching definitions based on the step count, we impose a single condition: the squared strike price is equal to the product of the two central terminal stock prices. For an even number of steps, this places the strike exactly on the central node; for an odd number, it places the strike at the geometric midpoint of the two central nodes. In both cases, this rule ensures that the strict call region begins at the same relative integer threshold, unifying the boundary condition without switching counting logic. We implement the condition in the generalized CRR family of \citet{chung2007}, whose reciprocal stretch parameter changes the terminal geometry without changing the two-state replication logic. The stretch has a unique closed-form solution and approaches one as $n$ grows, so the construction is locally close to CRR while exactly controlling the terminal payoff boundary.

The fixed relative endpoint yields a transparent valuation and error analysis. The European call price is a weighted difference of two binomial upper-tail probabilities, one under the stock numeraire and the other under the money-market numeraire. In the even phase, both strict tails contain a leading half-power continuity term, which cancels exactly at leading order in the call price by the Black--Scholes density identity. The corresponding term is absent in the odd phase. Consequently, the call has a stable first-order error coefficient within each phase. The resulting leading-order error constants for the even and odd phases need not be equal, but their difference is fully identified. This distinction matters operationally: same-phase observations can be extrapolated together, while an unadjusted all-$n$ sequence generally alternates between two legitimate tracks. The phase-gap formula also supplies a stringent unit test. A numerical program may reproduce plausible option prices while mishandling an exercise endpoint or an atom at the boundary. However, the phase-gap formula can provide a useful coefficient-level implementation check, complementing the verification of individual phase coefficients, terminal geometry and payoff conventions.

We make four contributions. First, we give a single geometric-center condition, an explicit positive GCRR stretch solution, and a strict exercise threshold valid for both parities; the even phase specializes to GCRR-XPC. Second, using the exact stock- and money-market-numeraire pricing identity, we obtain complete phase-wise expansions of European call prices in integer powers of $n^{-1}$ and explicit leading coefficients $A_0$ and $A_1$. Their closed-form difference distinguishes the remaining two-phase error from the irregular strike-location cycle of standard CRR. Third, this expansion proves $O(n^{-2})$ accuracy for same-phase Richardson extrapolation and explains why unadjusted adjacent-count extrapolation can have a nonzero limiting error. Fourth, we characterize the even-phase strike atom for cash-or-nothing digitals and show that its half-node correction removes the leading $O(n^{-1/2})$ boundary effect. We also establish the exact relationship with GCRR-XPC and the centered parameterization of \citet{joshi2009}. The numerical contributions focus on reliable refinement and auditable error coefficients.

The rest of the paper is organized as follows. Section~\ref{sec:model} develops the model and its terminal geometry, while Section~\ref{sec:pricing} derives the valuation, convergence, and extrapolation implications, followed by an analysis of digital options in Section~\ref{sec:digitals}. Section~\ref{sec:numerical} provides numerical evidence, and Section~\ref{sec:conclusion} concludes. Technical derivations are relegated to the appendices.

%% file: sections/02-model.tex
\section{The GCRR-GC model}\label{sec:model}

This section develops the core mechanics of the geometric-center GCRR tree. Section~\ref{sec:gcrr-tree} reviews the generalized CRR framework and formalizes the fractional strike location problem that causes irregular convergence. Section~\ref{sec:gc} then introduces the parity-free geometric-center condition and derives the unique closed-form stretch parameter that aligns the strict exercise threshold across both even and odd step counts.

\subsection{The GCRR tree and the terminal strike location}\label{sec:gcrr-tree}

Consider a non-dividend-paying stock with the current price $S_0 > 0$, constant risk-free rate $r$, volatility $\sigma > 0$, and maturity $T > 0$. For an $n$-period recombining tree, let $h = T/n$. The generalized CRR jump pair is
\[
u_n = \exp(\lambda_n \sigma \sqrt{h}), \qquad d_n = \exp\bigl(-\lambda_n^{-1} \sigma \sqrt{h}\bigr), \qquad \lambda_n > 0.
\]
The CRR tree is recovered at $\lambda_n = 1$. Under the money-market numeraire, the risk-neutral probability is
\[
p_n^B = \frac{e^{rh} - d_n}{u_n - d_n},
\]
provided $d_n < e^{rh} < u_n$. The terminal stock prices are
\[
S_{n,j} = S_0 u_n^{j} d_n^{\,n-j}, \qquad j = 0, 1, \ldots, n.
\]
Taking natural logarithms reveals an equally spaced lattice,
\[
\log S_{n,j} = \log S_0 + n \log d_n + j \ell_n, \qquad \ell_n = \log(u_n/d_n) > 0.
\]
The real-valued terminal index at which the lattice would equal the strike is
\[
\gamma_n = \frac{\log(K/S_0) - n \log d_n}{\ell_n}.
\]
The strict exercise threshold is given by
\begin{equation}\label{eq:threshold}
m_n = \min\{ j : S_{n,j} > K \}.
\end{equation}
For a generic tree, both $\gamma_n$ and $m_n$ fluctuate with the number of steps $n$. To track this geometry, we define the local location coordinate
\[
\Delta_n = 1 - 2\bigl(\lceil \gamma_n \rceil - \gamma_n\bigr),
\]
where $\lceil \gamma_n \rceil$ is the smallest integer greater than or equal to $\gamma_n$. For noninteger $\gamma_n$, $\Delta_n$ records the fractional position of the strike between its two neighboring log-price nodes; exact node hits are handled separately by the strict threshold $m_n$. It is useful for diagnostics: $\Delta_n = 0$ when the strike is exactly midway between adjacent log-price nodes, while exact node alignment ($\Delta_n = 1$) is managed separately through the strict threshold. The numerical problem is therefore not just whether the terminal law approaches the lognormal distribution, but whether the payoff boundary is sampled at a stable lattice phase.

\subsection{Parity-free geometric centering}\label{sec:gc}

Denote
\[
n = 2N + \eta, \qquad \eta \in \{0, 1\}.
\]
The two central terminal locations are $S_{n,N}$ and $S_{n,N+\eta}$. The GCRR-GC condition is
\begin{equation*}\label{eq:GC}
K^2 = S_{n,N} S_{n,N+\eta}. \tag{GC}
\end{equation*}
It combines a center-node rule when $n$ is even with a log-midpoint rule when $n$ is odd.

\begin{proposition}[Parity-free GCRR geometric center]\label{prop:gc}
Define
\[
\kappa_n = \frac{2 \log(K/S_0)}{\sigma \sqrt{nT}}
\]
and choose
\[
\lambda_n = \frac{\kappa_n + \sqrt{\kappa_n^2 + 4}}{2}.
\]
Then $\lambda_n$ is the unique positive GCRR stretch parameter satisfying the geometric centering condition. Moreover,
\[
\frac{S_{n,j}}{K} = \left(\frac{u_n}{d_n}\right)^{j - n/2},
\]
so that, for both $\eta = 0$ and $\eta = 1$,
\[
S_{n,j} > K \quad \Longleftrightarrow \quad j \geq N + 1.
\]
The stretch satisfies $\lambda_n = 1 + O(n^{-1/2})$, and the risk-neutral probability belongs to $(0,1)$ for all sufficiently large $n$.
\end{proposition}

The proof is in Appendix~\ref{app:geometry}. This result shows that geometric centering is structural rather than merely visual, converting the exercise boundary into an identical counting event across both phases. In the even phase, the node $j = N$ equals the strike and the strict call region begins one node above it. In the odd phase, the strike lies between $j = N$ and $j = N + 1$, and the strict call region begins at the upper middle node. Thus, both pricing tails start exactly at $N + 1$.

The construction also admits an exact centered log-jump representation. Let
\[
x = \log(K/S_0) \quad \text{and} \quad \delta_n = \sqrt{\frac{\sigma^2 T}{n} + \frac{x^2}{n^2}}.
\]
Then the jumps satisfy:
\begin{equation}\label{eq:jumps}
\log u_n = \frac{x}{n} + \delta_n, \qquad \log d_n = \frac{x}{n} - \delta_n.
\end{equation}
Equation~\eqref{eq:jumps} explicitly separates the $O(n^{-1})$ terminal centering shift, $x/n$, from the diffusion-scale half-width, $\delta_n$. Because $\delta_n = \sigma\sqrt{T/n} + O(n^{-3/2})$, GCRR-GC preserves the Black--Scholes diffusion scale. Its finite-step change is targeted at the strike location rather than at the limiting volatility.

%% file: sections/03-pricing.tex
\section{Pricing representation and phase-wise convergence}\label{sec:pricing}

This section derives the exact European option pricing formulas under the parity-free geometric-center condition and establishes their asymptotic behavior. Section~\ref{sec:valuation} expresses the call and put option prices through an exact two-numeraire tail representation. Section~\ref{sec:expansion} leverages this representation to prove phase-wise smooth convergence and explicitly identifies the coefficient gap between the even and odd phases. Finally, Section~\ref{sec:extrapolation} demonstrates how this explicit gap informs numerical extrapolation and phase alignment.

\subsection{Exact two-numeraire valuation}\label{sec:valuation}

The stock-numeraire probability is
\[
p_n^S = p_n^B u_n e^{-rh}.
\]
For $n = 2N + \eta$, define the common upper-tail function
\[
\Psi_{N,\eta}(p) = \sum_{j=N+1}^{2N+\eta} \binom{2N+\eta}{j} p^{j} (1-p)^{2N+\eta-j}.
\]
It is the probability that a $\mathrm{Bin}(n,p)$ random variable is at least $N + 1$. The geometric-center condition matters because both the stock and strike components of the call use this same endpoint.

\begin{proposition}[Exact pricing representation]\label{prop:pricing}
The GCRR-GC European call and put option prices satisfy
\begin{subequations}\label{eq:pricing}
\begin{equation}\label{eq:call}
C_{N,\eta} = S_0 \Psi_{N,\eta}(p_n^S) - K e^{-rT} \Psi_{N,\eta}(p_n^B),
\end{equation}
and
\begin{equation}\label{eq:put}
P_{N,\eta} = C_{N,\eta} - S_0 + K e^{-rT}.
\end{equation}
\end{subequations}
\end{proposition}

The proof follows from the strict threshold~\eqref{eq:threshold} and the identity
\[
e^{-rT} S_{n,j} (p_n^B)^{j} (1 - p_n^B)^{n-j} = S_0 (p_n^S)^{j} (1 - p_n^S)^{n-j},
\]
and is given in Appendix~\ref{app:geometry}.

The representation has a direct financial interpretation. The first tail values the stock delivered in the exercise states under the stock numeraire. The second values the strike payment under the money-market numeraire. In an uncentered tree, the exercise endpoint moves with the strike phase. Here the endpoint is fixed, so the remaining asymptotic difference can be traced to the two parity-specific continuity corrections rather than to an uncontrolled sequence of floor and ceiling changes.

\subsection{Phase-wise expansion and the explicit phase gap}\label{sec:expansion}

Let
\[
d_1 = \frac{\log(S_0/K) + (r + \sigma^2/2) T}{\sigma \sqrt{T}}, \qquad d_2 = d_1 - \sigma \sqrt{T},
\]
and let $\Phi$ and $\phi$ denote the standard normal distribution and density functions, respectively. The exact probability formulas implied by~\eqref{eq:jumps} yield
\begin{equation}\label{eq:prob-expansion}
\begin{aligned}
p_n^B &= \frac12 + \frac{d_2}{2\sqrt{n}} + \frac{\rho_B}{2 n^{3/2}} + O(n^{-5/2}), \\
p_n^S &= \frac12 + \frac{d_1}{2\sqrt{n}} + \frac{\rho_S}{2 n^{3/2}} + O(n^{-5/2}),
\end{aligned}
\end{equation}
where $\rho_B$ and $\rho_S$ are given in Appendix~\ref{app:geometry}. A notable feature is the absence of $n^{-1}$ terms. For the common central tail, the continuity-corrected endpoint is
\[
N + \frac12 = \frac{n}{2} + \chi_\eta, \qquad \chi_\eta = \frac{1 - \eta}{2}.
\]
Thus the even phase has a half-unit continuity displacement and the odd phase has none. Combining the half-node expansion in Appendix~\ref{app:central-tail} with the central-atom estimate in Appendix~\ref{app:digital-symmetry} yields the following strict-tail expansion.
\begin{equation}\label{eq:tail-expansion}
\Psi_{N,\eta}\bigl(p_n(a,\rho)\bigr) = \Phi(a) - \frac{2\chi_\eta}{\sqrt{n}} \phi(a) + \frac{1}{n} \left[ \rho + \frac{a^3}{4} + \frac{2\eta - 1}{4} a \right] \phi(a) + O(n^{-3/2}),
\end{equation}
for
\[
p_n(a,\rho) = \frac12 + \frac{a}{2\sqrt{n}} + \frac{\rho}{2 n^{3/2}} + O(n^{-5/2}).
\]
Each of the two tails in~\eqref{eq:call} contains a phase-dependent $n^{-1/2}$ term. Those terms cancel in the call option because
\begin{equation}\label{eq:density-identity}
S_0 \phi(d_1) = K e^{-rT} \phi(d_2).
\end{equation}
This cancellation is the financial counterpart of combining the stock and strike components of the payoff.

\begin{theorem}[Phase-wise call-price expansion]\label{thm:expansion}
Fix $S_0 > 0$, $K > 0$, $T > 0$, $\sigma > 0$, and $r \in \mathbb{R}$. Let $n = 2N + \eta$, $\eta \in \{0,1\}$, and use the GCRR-GC construction. Along each fixed phase there exist finite, explicitly computable constants $A_\eta$ and $B_\eta$ such that the European call price admits an asymptotic expansion in integer powers of $n^{-1}$. In particular,
\begin{equation}\label{eq:price-expansion}
C_{N,\eta} = C_{\BS} + \frac{A_\eta}{n} + \frac{B_\eta}{n^2} + O(n^{-3}),
\end{equation}
where $n = 2N + \eta$, $C_{\BS} = S_0 \Phi(d_1) - K e^{-rT} \Phi(d_2)$.

The leading coefficient $A_\eta$ has the following expression:
\begin{equation}\label{eq:A-eta}
A_\eta = S_0 \phi(d_1) \left[ \rho_S - \rho_B + \frac{d_1^3 - d_2^3}{4} + \frac{2\eta - 1}{4} (d_1 - d_2) \right].
\end{equation}
The coefficient $B_\eta$ is provided in Appendix~\ref{app:central-tail}. The expansion and its remainder hold uniformly when the fixed model parameters range over a compact set on which $S_0, K, T, \sigma$ remain bounded away from zero.
\end{theorem}

The proof is in Appendix~\ref{app:coefficients}.

The theorem establishes ordinary smooth behavior along each parity subsequence. It does not assert that the combined sequence $n(C_n - C_{\BS})$ has one limit. The even and odd constants can differ because the two central geometries have different lattice continuity corrections.

\begin{corollary}[Phase-gap identity]\label{cor:phase-gap}
The difference between the odd- and even-phase coefficients is
\begin{equation}\label{eq:phase-gap}
A_1 - A_0 = \frac12 S_0 \phi(d_1) \sigma \sqrt{T} = \frac12 K e^{-rT} \phi(d_2) \sigma \sqrt{T}.
\end{equation}
The phase gap is positive for $S_0, \sigma, T > 0$ and is independent of the less transparent coefficients $\rho_B$ and $\rho_S$.
\end{corollary}

The proof is in Appendix~\ref{app:proof-cor33}. This is the paper's most directly testable implication. The individual limits depend on the higher-order probability-calibration coefficients, whereas their difference is given explicitly by~\eqref{eq:phase-gap} and does not depend on those coefficients.

\subsection{Extrapolation and phase alignment}\label{sec:extrapolation}

The complete phase-wise expansion makes extrapolation consequences precise. For step counts $n$ and $n + 2$ of the same parity, define
\[
\widehat{C}_n^{\mathrm{same}} = \frac{(n+2) C_{n+2} - n C_n}{2}.
\]
Because both inputs have the same coefficients $A_\eta$ and $B_\eta$, Appendix~\ref{app:central-tail} implies
\[
\widehat{C}_n^{\mathrm{same}} - C_{\BS} = -\frac{B_\eta}{n(n+2)} + O(n^{-3}) = O(n^{-2}).
\]
In contrast, if $n$ is even, adjacent-count extrapolation combines different phase coefficients and satisfies
\[
\widehat{C}_n^{\mathrm{adj}} = (n+1) C_{n+1} - n C_n = C_{\BS} + (A_1 - A_0) + O(n^{-1}).
\]
Thus its error can converge to the nonzero phase gap, although both input prices converge to Black--Scholes. The explicit correction $\Delta A = A_1 - A_0$ suggests the phase-adjusted series
\[
C_n^{\mathrm{PA}} = C_{N,\eta} - \eta \frac{\Delta A}{n}.
\]
Both adjusted phases now have the common leading coefficient $A_0$. For even $n$, the adjacent Richardson combination of phase-adjusted prices obeys
\[
(n+1) C_{n+1}^{\mathrm{PA}} - n C_n^{\mathrm{PA}} - C_{\BS} = \frac{B_1 - B_0}{n} + O(n^{-2}).
\]
Phase adjustment therefore restores convergence of adjacent-count extrapolation, without generally making it second order. Same-phase Richardson remains the natural higher-order accelerator. These statements explain the distinct behaviors reported in Table~\ref{tab:extrapolation}.

%% file: sections/04-digitals.tex
\section{Digital options and the boundary atom}\label{sec:digitals}

The geometric-center condition creates a distinction that is invisible for vanilla options. In the even phase, $S_{n,N} = K$; in the odd phase, no terminal node equals the strike. A call or put option pays zero at equality, so the inclusion convention at the central node does not change its value. A cash-or-nothing digital has a jump. Switching from a strict payoff $\mathbf{1}_{\{S_T > K\}}$ to a weak payoff $\mathbf{1}_{\{S_T \geq K\}}$ increases its price by the discounted probability mass at the strike; the half-node payoff increases it by half of that amount.

Define the strict and half-node corrected payoffs by
\begin{equation}\label{eq:digital-payoffs}
D^{\str} = \mathbf{1}_{\{S_T > K\}}, \qquad D^{\hn} = \mathbf{1}_{\{S_T > K\}} + \frac12 \mathbf{1}_{\{S_T = K\}}.
\end{equation}
The strict digital price is
\[
D_{N,\eta}^{\str} = e^{-rT} \Psi_{N,\eta}(p_n^B).
\]
The corresponding half-node corrected tail is defined as
\begin{equation}\label{eq:hn-tail}
\Psi_{N,\eta}^{\hn}(p) = \Psi_{N,\eta}(p) + \frac{1 - \eta}{2} \binom{2N}{N} p^{N} (1-p)^{N},
\end{equation}
which yields the corrected digital option price $D_{N,\eta}^{\hn} = e^{-rT} \Psi_{N,\eta}^{\hn}(p_n^B)$. By symmetry, evaluating this corrected tail at $p = 1/2$ produces the exact identity
\begin{equation}\label{eq:hn-half}
\Psi_{N,0}^{\hn}(1/2) = \Psi_{N,1}^{\hn}(1/2) = \frac12.
\end{equation}
At this probability, the even central atom satisfies
\begin{equation}\label{eq:central-atom}
\binom{2N}{N} 2^{-2N} \sim \frac{1}{\sqrt{\pi N}} = \sqrt{\frac{2}{\pi n}}.
\end{equation}
The atom therefore vanishes in the continuous limit but acts as a leading-order term for the strict digital error. The half-node convention is not an arbitrary smoothing device; rather, it is the payoff-level continuity correction induced by the parity-free terminal geometry. It removes the leading boundary imbalance between the two phases while leaving the odd phase unchanged. For a general probability $p_n^B$, the conclusion remains valid, as shown by the asymptotic calculation in Appendix~\ref{app:coefficients}.

%% file: sections/05-numerical.tex
\section{Numerical evidence}\label{sec:numerical}

This section evaluates the finite-step performance of the GCRR-GC model against established benchmarks. Section~\ref{sec:design} details the experimental design and reference models. Section~\ref{sec:results} examines price convergence, terminal strike-location geometry, phase-wise asymptotic coefficients, and extrapolation performance. Section~\ref{sec:digital-evidence} investigates the boundary convention for digital options and evaluates the half-node correction.

\subsection{Design and benchmarks}\label{sec:design}

\begin{figure}[tbp]
\centering
\begin{subfigure}{\textwidth}
  \centering
  \includegraphics[width=0.75\textwidth]{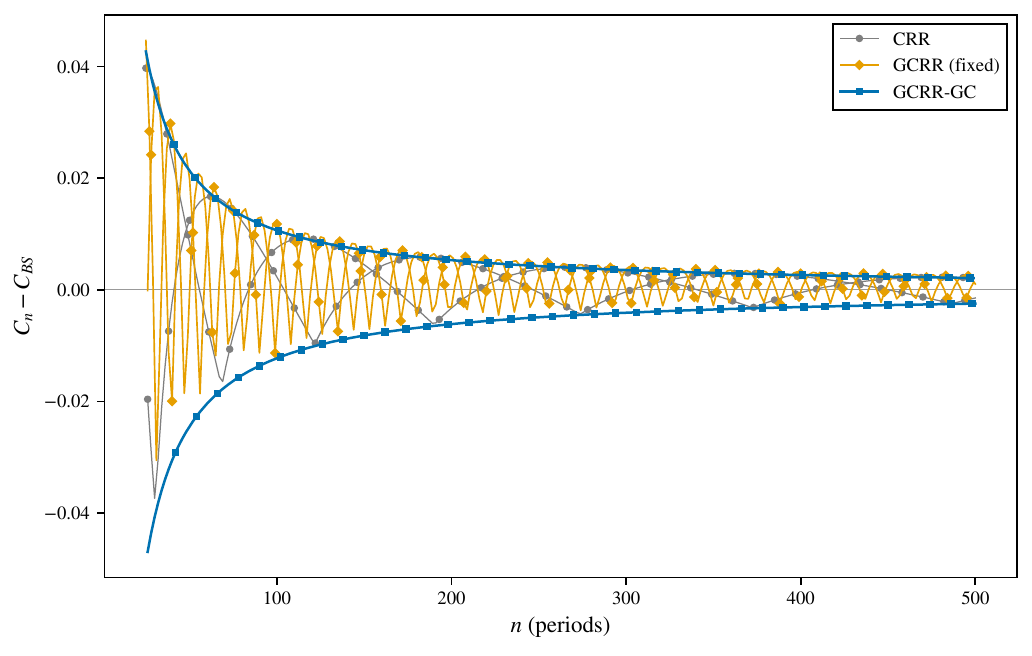}
  \caption{$K = 95$ (in the money)}\label{fig:raw-itm}
\end{subfigure}

\medskip
\begin{subfigure}{\textwidth}
  \centering
  \includegraphics[width=0.75\textwidth]{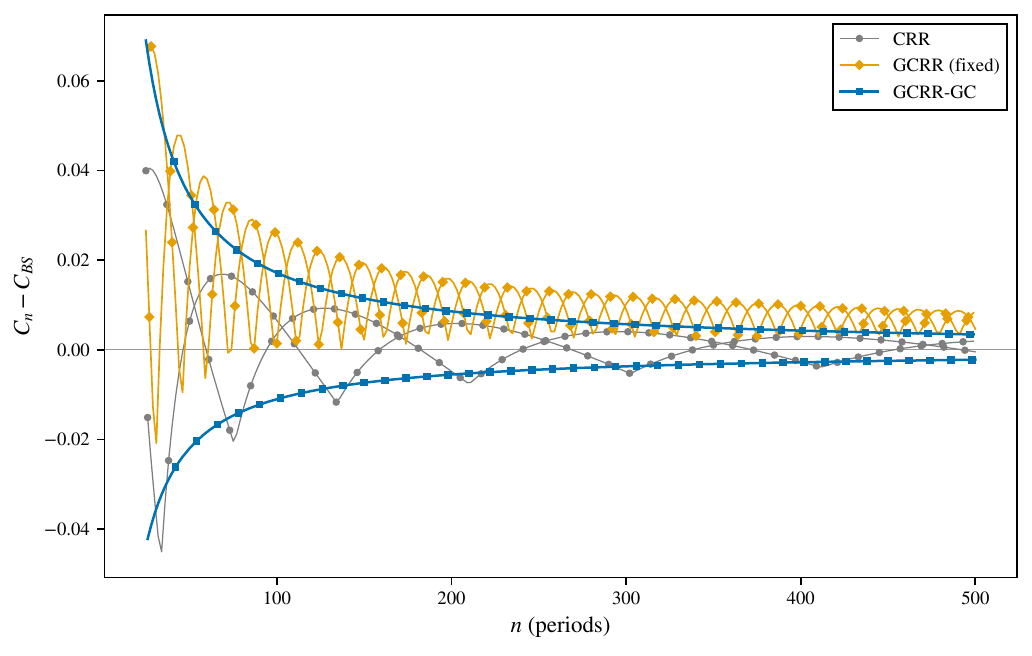}
  \caption{$K = 105$ (out of the money)}\label{fig:raw-otm}
\end{subfigure}
\caption{\textbf{Raw European Call Pricing Errors.} Signed errors $C_n - C_{\BS}$ for CRR, fixed-stretch GCRR ($\lambda = 1.1$), and GCRR-GC, with $S_0 = 100$, $r = 0.06$, $\sigma = 0.20$, $T = 0.5$, and $25 \leq n \leq 500$. Panel (a): $K = 95$ (in the money); panel (b): $K = 105$ (out of the money). GCRR-GC is plotted as two distinct trajectories corresponding to even and odd step counts; these represent the two phases of the same model, not separate pricing schemes. Markers are displayed at every sixth plotted point to improve legibility.}
\label{fig:raw}
\end{figure}

The numerical experiments are designed to test mechanisms and theorem coefficients, not merely to rank prices. The primary cases use
\[
S_0 = 100, \qquad K \in \{95, 105\}, \qquad r = 0.06, \qquad \sigma = 0.20, \qquad T = 0.5,
\]
with $25 \leq n \leq 500$ for Figures~\ref{fig:raw}--\ref{fig:geometry} and \ref{fig:oa-strict}--\ref{fig:oa-halfnode}. Tables~\ref{tab:main} and~\ref{tab:extrapolation} use benchmark counts $n \in \{50, 100, 500, 1000, 5000\}$, with $n + 1$ and $n + 2$ where required by the benchmark or extrapolation method. Table~\ref{tab:phase-gap} estimates the phase-wise asymptotic coefficients using base step counts $b \in \{1000,\allowbreak 2000,\allowbreak 5000,\allowbreak 10000,\allowbreak 20000,\allowbreak 50000,\allowbreak 100000\}$, with $n = b + \eta$ for $\eta \in \{0, 1\}$.

The two strikes provide paired in-the-money and out-of-the-money cases without the at-the-money degeneracy. When $K = S_0$, the centering equation gives $\kappa_n = 0$ and $\lambda_n = 1$, so GCRR-GC coincides exactly with CRR; at-the-money cases are therefore useful consistency checks but weak illustrations of the model's distinct geometry.

The robustness panel follows the compact WAND-style design, named for \citet*{widdicks2002}, using the following parameter combinations:
\[
S_0 = 40, \qquad r = 0.06, \qquad K \in \{35, 45\}, \qquad \sigma \in \{0.20, 0.40\}, \qquad T \in \{0.25, 0.50\}.
\]
This panel is used in Table~\ref{tab:phase-gap} and Online Appendix Table~\ref{tab:oa-rms} to evaluate the phase-wise coefficients and the robustness of pricing errors across different strikes, volatilities, and maturities.

Four benchmark models are compared with the proposed GCRR-GC model. CRR represents the standard moving-grid baseline. A fixed-stretch GCRR tree with constant $\lambda = 1.1$, included in Figure~\ref{fig:raw}, distinguishes the availability of a stretch parameter from its use in enforcing geometric centering. \citeauthor{tian1999}'s \citeyearpar{tian1999} flexible binomial model adjusts a tilt parameter to place the strike exactly on a terminal node. Although this fixes the strike's position relative to a terminal node, the aligned node need not be central, and its distance from the central node changes with $n$, producing the integer threshold jumps illustrated in Figure~\ref{fig:geometry}. Tian's model is included in Table~\ref{tab:main}, Figures~\ref{fig:scaled}--\ref{fig:geometry}, and Table~\ref{tab:oa-rms}.

The drift-adjusted centered benchmark follows \citet{joshi2009}, with
\[
\log u_n = \frac{\log(K/S_0)}{n} + \sigma\sqrt{T/n}, \qquad \log d_n = \frac{\log(K/S_0)}{n} - \sigma\sqrt{T/n},
\]
and risk-neutral probability $p_n^B$ as specified in Section~\ref{sec:gcrr-tree}. For odd $n$, this construction places the strike at the geometric midpoint of the two central terminal nodes. GCRR-GC and Joshi share the same logarithmic centering shift but differ only in the per-step half-width, $\delta_n$ in equation~\eqref{eq:jumps} for GCRR-GC versus $\sigma\sqrt{T/n}$ for Joshi, which changes their risk-neutral probabilities and hence their finite-step option prices, as shown in Table~\ref{tab:main}.

Although Joshi focuses on odd step counts, the same drift-adjusted parameterization also satisfies~\eqref{eq:GC} at even step counts, where the strike coincides with the central terminal node. GCRR-GC implements~\eqref{eq:GC} within the generalized CRR stretch family for both parities, and Sections~\ref{sec:pricing}--\ref{sec:digitals} analyze the resulting phase-wise pricing coefficients and digital boundary effects. Following Joshi's specification, the benchmark is evaluated only at odd step counts. For nominal even counts in Table~\ref{tab:main} and Table~\ref{tab:oa-rms}, it is evaluated at the adjacent odd count $n + 1$. Joshi's model is included in Table~\ref{tab:main}, Figure~\ref{fig:scaled}, Figures~\ref{fig:oa-strict}--\ref{fig:oa-halfnode}, and Table~\ref{tab:oa-rms}.

For even $n$, GCRR-GC is exactly the GCRR-XPC model of \citet{chung2007}. Indeed, both constructions impose
\[
K = S_0 u_n^{n/2} d_n^{n/2},
\]
and both select the unique positive GCRR stretch satisfying this equation. Appendix~\ref{app:relations} establishes this even-step identity, the effective-volatility correspondence with Joshi's centered tree, and explains why the two parameterizations share the same leading phase gap, as well as the limits of this invariance. The even-step identity provides an external replication benchmark. In Online Appendix Table~\ref{tab:oa-rms}, our CRR and \citet{tian1999} RMS errors reproduce the values reported by \citet[Table~3]{chung2007} to all three reported significant figures; the comparison with the published GCRR-XPC values is discussed in the Online Appendix.

All pricing errors are defined by
\[
e_n = C_n - C_{\BS},
\]
where $C_{\BS}$ is the Black--Scholes call option price. The tables compute errors from unrounded numerical prices; displayed prices are rounded only for presentation.

European call prices in Table~\ref{tab:main}, Figures~\ref{fig:raw}--\ref{fig:scaled}, and Table~\ref{tab:oa-rms} are evaluated by backward induction in double precision. Digital-option calculations in Figures~\ref{fig:oa-strict}--\ref{fig:oa-halfnode} use binomial survival-function evaluations in double precision. Tables~\ref{tab:phase-gap} and~\ref{tab:extrapolation} employ the exact two-tail representation of Proposition~\ref{prop:pricing}, with tree parameters, binomial probabilities, and option prices computed using 40-digit arithmetic in mpmath. The binomial upper tails are evaluated by direct summation of the corresponding binomial terms.

Table~\ref{tab:phase-gap} estimates the phase-wise asymptotic coefficients through a least-squares fit of
\[
n\, e_n = A_\eta + c_{1,\eta}\, n^{-1/2} + c_{2,\eta}\, n^{-1}, \qquad n = b + \eta,
\]
separately for each $\eta \in \{0, 1\}$ over the phase-separated step-count grid specified above, where $\widehat{A}_\eta$ denotes the least-squares estimate of the intercept. Table~\ref{tab:extrapolation} evaluates Richardson extrapolation and phase adjustment using the same high-precision pricing framework. The additional precision is important because both the scaled errors $n e_n$ in Table~\ref{tab:phase-gap} and the weighted price combinations in Richardson extrapolation amplify rounding errors by factors of order $n$.

\subsection{Price convergence, strike geometry, the phase gap, and extrapolation}\label{sec:results}

Figure~\ref{fig:raw} distinguishes three types of finite-step behavior. CRR displays the familiar sawtooth pattern: the error changes sign and amplitude as the strike crosses successive locations in the terminal grid. Over $25 \leq n \leq 500$, the CRR error changes sign approximately 300 times. The fixed-stretch GCRR model remains irregular, although its observed errors are still of order $1/n$. A constant stretch $\lambda = 1.1$ displaces the center of the terminal lattice relative to $S_0$ by
\[
\frac{\sigma\sqrt{nT}}{2}\bigl(\lambda - \lambda^{-1}\bigr)
\]
in log-price units. This displacement grows as $\sqrt{n}$, reaching approximately 0.30 at $n = 500$. Consequently, the terminal lattice center moves progressively away from the strike rather than maintaining a fixed strike location. For $K = 105$ and $n \geq 400$, the maximum absolute error of fixed-stretch GCRR is approximately twice that of GCRR-GC ($9.8 \times 10^{-3}$ versus $4.3 \times 10^{-3}$); for $K = 95$, their maximum errors are similar ($3.2 \times 10^{-3}$ versus $3.1 \times 10^{-3}$).

GCRR-GC removes the uncontrolled location cycle. Its combined all-$n$ errors can still display a visible even-odd separation, but within each parity subsequence the errors contract regularly toward zero. This remaining two-track pattern is the phase effect predicted by Theorem~\ref{thm:expansion}, not a return of the CRR sawtooth.

\begin{figure}[tbp]
\centering
\begin{subfigure}{\textwidth}
  \centering
  \includegraphics[width=\textwidth]{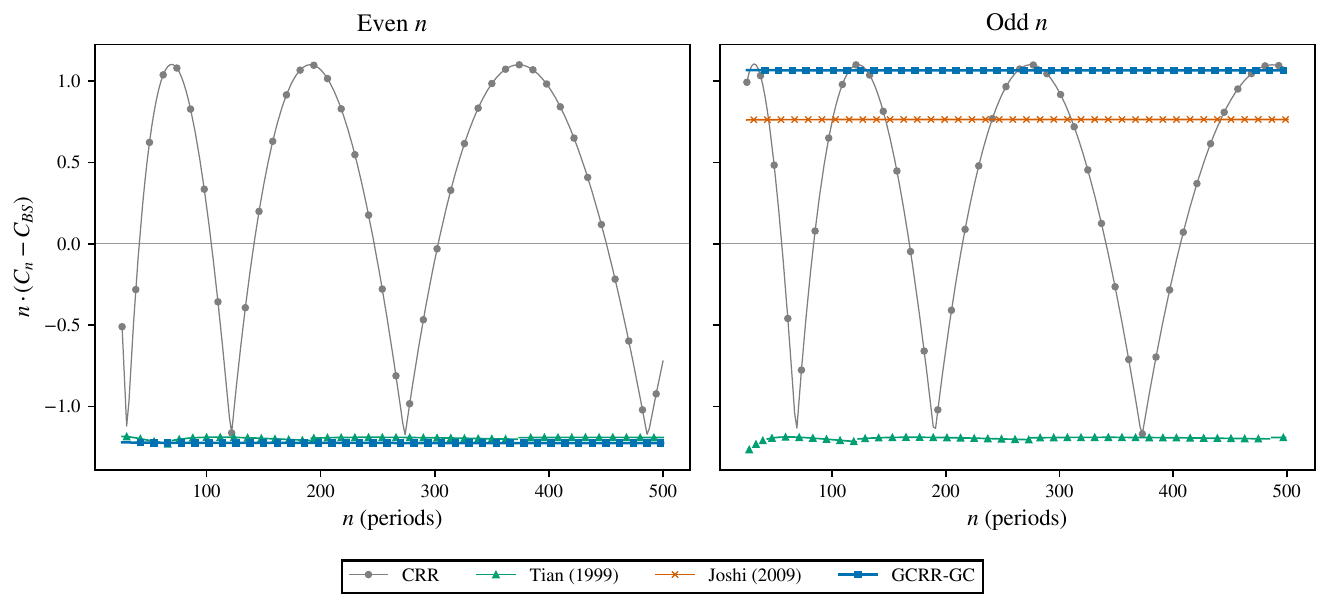}
  \caption{$K = 95$ (in the money)}\label{fig:scaled-itm}
\end{subfigure}

\medskip
\begin{subfigure}{\textwidth}
  \centering
  \includegraphics[width=\textwidth]{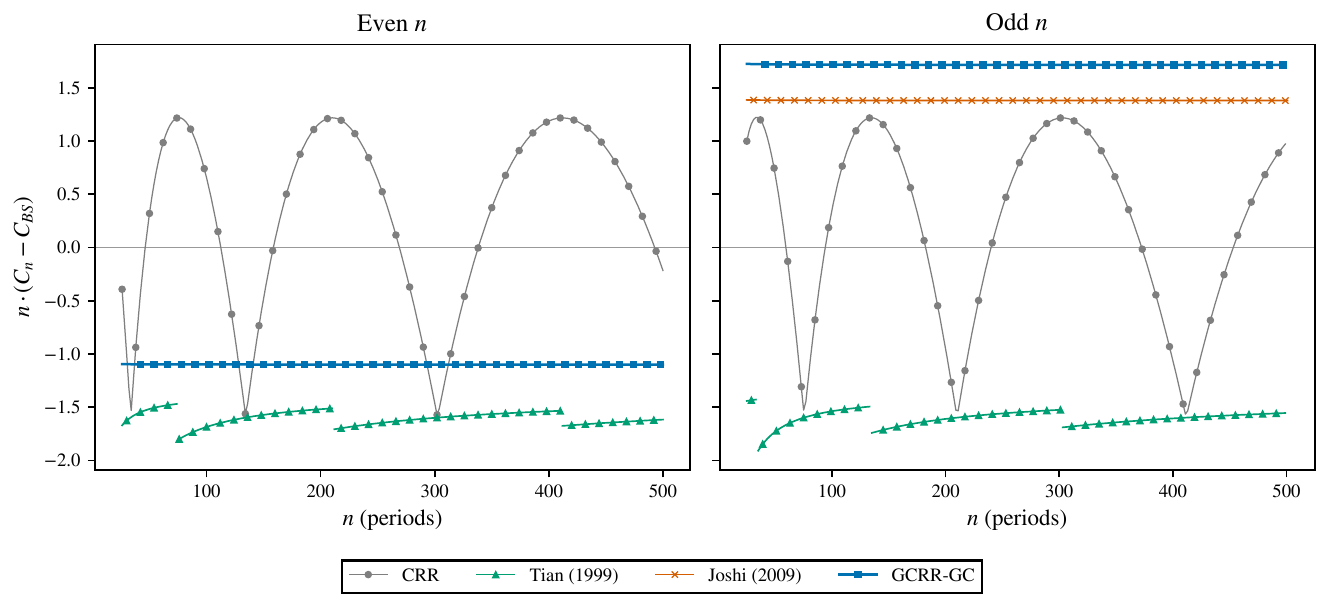}
  \caption{$K = 105$ (out of the money)}\label{fig:scaled-otm}
\end{subfigure}
\caption{\textbf{Phase-wise Scaled European Call Pricing Errors.} Scaled errors $n(C_n - C_{\BS})$ for CRR, \citet{tian1999}, \citet{joshi2009}, and GCRR-GC, separated by even and odd step counts, with $S_0 = 100$, $r = 0.06$, $\sigma = 0.20$, $T = 0.5$, and $25 \leq n \leq 500$. Panel (a): $K = 95$ (in the money); panel (b): $K = 105$ (out of the money). Joshi's benchmark is evaluated only at odd step counts. Tian's trajectories are intentionally broken at jumps associated with changes in the strike node's position relative to the center; these breaks do not indicate missing observations.}
\label{fig:scaled}
\end{figure}

Figure~\ref{fig:scaled} makes the distinction explicit by plotting $n(C_n - C_{\BS})$ separately for even and odd $n$. The GCRR-GC observations form two tight bands, one approaching $A_0$ and the other approaching $A_1$. The vertical distance between the two bands is the phase gap $A_1 - A_0$. For $K = 105$, the limiting coefficients are approximately $A_0 = -1.100$ and $A_1 = 1.716$; for $K = 95$, they are $A_0 = -1.224$ and $A_1 = 1.066$. The corresponding phase gaps are 2.816 and 2.290, respectively, in agreement with Corollary~\ref{cor:phase-gap}.

Since the price remainder is $O(n^{-2})$, the residual variation of the scaled error is $O(n^{-1})$. Tian's scaled errors exhibit piecewise-smooth behavior interrupted by jumps when the strike-aligned terminal node changes its position relative to the center. For $K = 105$, the even-phase series exhibits three such jumps over the plotted range, at $n = 76$, $212$ and $412$. The odd-phase series exhibits corresponding jumps at $n = 35$, $135$ and $303$. At $K = 95$, by contrast, no comparable jumps are visually apparent in either phase, with jump magnitudes below 0.05. Joshi's odd-phase scaled errors approach their own constants, approximately 1.381 for $K = 105$ and 0.765 for $K = 95$. These differ from the corresponding GCRR-GC coefficients despite the shared central strike-location geometry.

For the non-at-the-money cases shown here, CRR does not produce comparable stable bands because its fractional strike location continues to move within each parity subsequence. The figure therefore gives the operational content of phase-wise smoothness: GCRR-GC observations of the same phase are the natural inputs for Richardson-type extrapolation because they share the same leading coefficient, whereas adjacent unadjusted observations generally do not.

\begin{figure}[tbp]
\centering
\includegraphics[width=\textwidth]{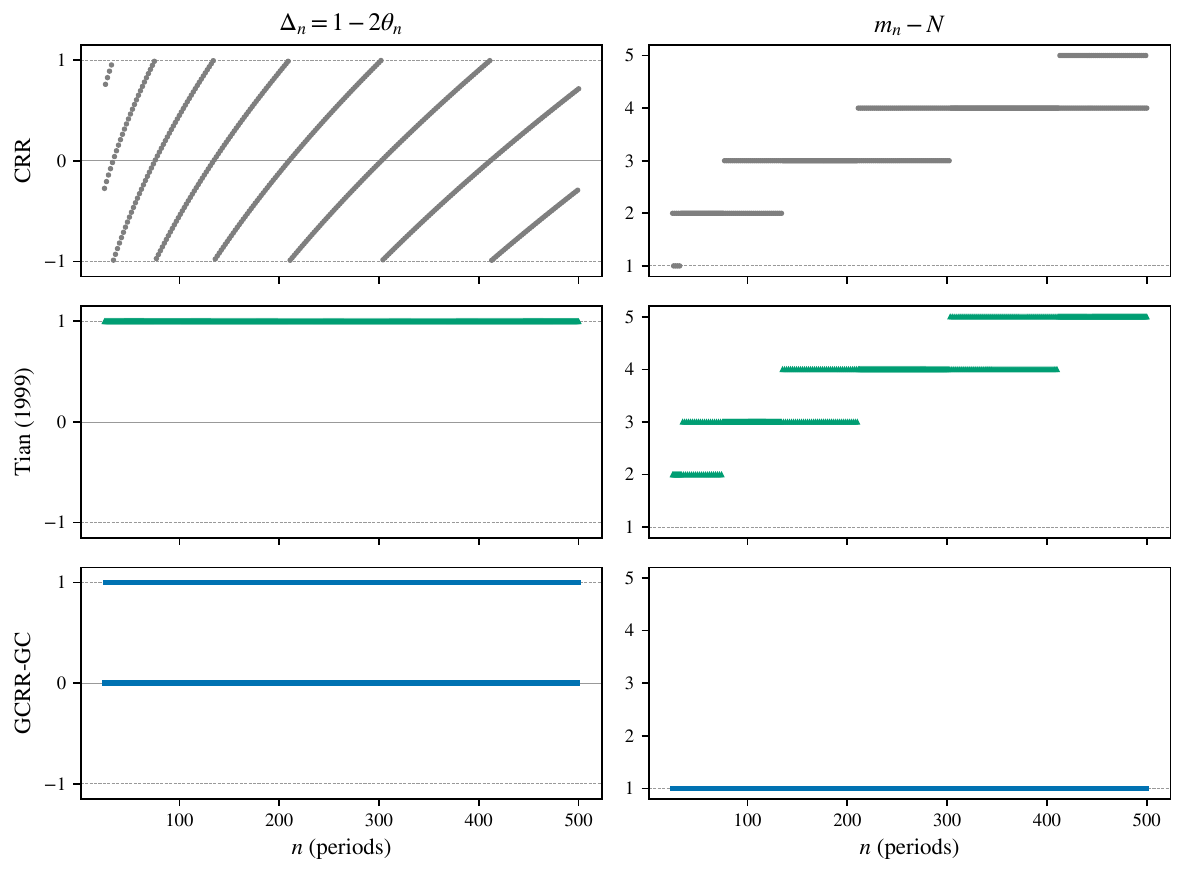}
\caption{\textbf{Terminal Strike-location Geometry and Strict Exercise Thresholds.} Strike-location coordinate $\Delta_n$ (left column) and strict exercise threshold relative to the center, $m_n - N$ (right column), where $N = \lfloor n/2 \rfloor$, for CRR, \citet{tian1999}, and GCRR-GC, with $K = 105$, $S_0 = 100$, $r = 0.06$, $\sigma = 0.20$, $T = 0.5$, and $25 \leq n \leq 500$. Each row corresponds to one pricing scheme. Markers are displayed without connecting lines, and vertical axes are shared within each column to permit direct comparison. Under GCRR-GC, $\Delta_n = 1$ for even $n$ and $\Delta_n = 0$ for odd $n$, while $m_n - N = 1$ in both phases. For CRR, the threshold sometimes occupies two distinct levels across alternating even and odd step counts. Joshi is omitted because its odd-phase strike-location geometry coincides with that of GCRR-GC.}
\label{fig:geometry}
\end{figure}

Figure~\ref{fig:geometry} verifies the geometric mechanism directly for the out-of-the-money case $K = 105$. Under the coordinate used in Section~\ref{sec:gcrr-tree}, $\Delta_n = 1$ indicates that the strike is exactly on a terminal node and $\Delta_n = 0$ indicates that it lies at the log-midpoint of the two neighboring nodes. GCRR-GC is therefore locked at $\Delta_n = 1$ for even $n$ and $\Delta_n = 0$ for odd $n$. More importantly, the strict exercise threshold satisfies $m_n - N = 1$ in both phases. Tian maintains $\Delta_n = 1$ at every step count, but its strict threshold relative to the center, $m_n - N$, increases from 2 to 5 over the shown range. Thus, aligning the strike with a terminal node does not itself control the location of that node relative to the lattice center. CRR controls neither quantity: both its location coordinate and strict threshold vary, with $m_n - N$ taking values from 1 to 5 and sometimes exhibiting distinct even- and odd-step levels. Joshi is omitted because its odd-phase strike-location geometry coincides with that of GCRR-GC.

The figure connects the price evidence to Proposition~\ref{prop:gc} and shows that the observed phase-wise regularity is produced by the terminal geometry, not merely by introducing another free parameter. Together, Figures~\ref{fig:raw} and~\ref{fig:geometry} provide complementary controls: fixed-stretch GCRR demonstrates that introducing a stretch parameter without centering is insufficient, while Tian demonstrates that fixing the strike on a terminal node without controlling its central position does not guarantee phase-wise regularity. At $K = 105$, Tian's scaled errors exhibit jumps as the strict threshold moves, whereas at $K = 95$, the corresponding changes are too small to produce visible discontinuities in Figure~\ref{fig:scaled}.

Table~\ref{tab:main} complements the figures with prices and signed errors at conventional benchmark counts. It also guards against an overly strong interpretation of the figures. No model uniformly minimizes absolute pricing error. CRR achieves the smallest absolute pricing error in nine of the ten reported strike-step comparisons. The only exception is $K = 105$, $n = 1000$, where GCRR-GC is most accurate. Moreover, at $K = 95$, GCRR-GC has the largest absolute error among the four models at every reported count. Thus, the numerical evidence does not support a claim of superior pointwise accuracy for GCRR-GC. CRR's errors, however, remain oscillatory and do not provide a stable local refinement path.

The even-phase GCRR-GC errors are approximately proportional to $1/n$. For $K = 95$, for example, the errors are approximately $-0.02444$, $-0.01223$, $-0.00245$, $-0.00122$, and $-0.00024$ as $n$ moves through $50$, $100$, $500$, $1000$, and $5000$. The out-of-the-money case shows the same inverse-step pattern. More precisely, the scaled GCRR-GC errors $n e_n$ remain between approximately $-1.222$ and $-1.224$ for $K = 95$, and between $-1.098$ and $-1.100$ for $K = 105$. Tian's scaled errors are similarly regular for $K = 95$, ranging from approximately $-1.19$ to $-1.21$, but vary irregularly for $K = 105$. Joshi's odd-step scaled errors are also stable, approaching approximately 0.765 and 1.381 for $K = 95$ and $K = 105$, respectively. This regularity, rather than pointwise accuracy, motivates phase-aware extrapolation. As Table~\ref{tab:extrapolation} demonstrates, same-phase Richardson extrapolation reduces the GCRR-GC error to approximately $3.4 \times 10^{-9}$ at $n = 5000$ for $K = 105$. \citet{joshi2009} proves that two-point Richardson extrapolation of his tree attains $O(n^{-2})$. The contribution of GCRR-GC therefore lies not in superior raw accuracy, but in implementing geometric centering within the GCRR family at both parities and explicitly characterizing the associated phase gap.

\begin{table}[tbp]
\centering
\caption{\textbf{Convergence of Binomial Schemes at Primary Non-at-the-money Cases.} European call prices and signed pricing errors $C_n - C_{\BS}$ for CRR, GCRR-GC, \citet{tian1999}, and \citet{joshi2009}, at step counts $n \in \{50, 100, 500, 1000, 5000\}$. Parameters are $S_0 = 100$, $r = 0.06$, $\sigma = 0.20$, and $T = 0.5$. Panel (a): $K = 105$ (out of the money); panel (b): $K = 95$ (in the money). The final row of each panel reports the corresponding Black--Scholes price. All counts are even, so the GCRR-GC entries are in the even phase.}
\label{tab:main}
\footnotesize
\setlength{\tabcolsep}{0pt}
\begin{tabular*}{\textwidth}{@{\extracolsep{\fill}} r rr rr rr rr @{}}
\toprule
 & \multicolumn{2}{c}{CRR} & \multicolumn{2}{c}{GCRR-GC} & \multicolumn{2}{c}{\citet{tian1999}} & \multicolumn{2}{c}{\citet{joshi2009}} \\
\cmidrule(lr){2-3} \cmidrule(lr){4-5} \cmidrule(lr){6-7} \cmidrule(l){8-9}
$n$ & Price & Error & Price & Error & Price & Error & Price & Error \\
\midrule
\multicolumn{9}{@{}l}{\emph{Panel (a): $K = 105$ (out of the money)}} \\
\addlinespace[2pt]
50   & 4.798749 & \sci{6.408}{-3}  & 4.770380 & \sci{-2.196}{-2} & 4.762003 & \sci{-3.034}{-2} & 4.819472 & \sci{2.713}{-2} \\
100  & 4.798910 & \sci{6.569}{-3}  & 4.781351 & \sci{-1.099}{-2} & 4.775483 & \sci{-1.686}{-2} & 4.806026 & \sci{1.368}{-2} \\
500  & 4.791910 & \sci{-4.312}{-4} & 4.790142 & \sci{-2.199}{-3} & 4.789107 & \sci{-3.234}{-3} & 4.795097 & \sci{2.756}{-3} \\
1000 & 4.793535 & \sci{1.194}{-3}  & 4.791241 & \sci{-1.100}{-3} & 4.790782 & \sci{-1.559}{-3} & 4.793720 & \sci{1.379}{-3} \\
5000 & 4.792378 & \sci{3.718}{-5}  & 4.792121 & \sci{-2.200}{-4} & 4.792023 & \sci{-3.180}{-4} & 4.792617 & \sci{2.761}{-4} \\
BS   & 4.792341 &                  & 4.792341 &                  & 4.792341 &                  & 4.792341 &                 \\
\addlinespace
\multicolumn{9}{@{}l}{\emph{Panel (b): $K = 95$ (in the money)}} \\
\addlinespace[2pt]
50   & 10.202537 & \sci{1.248}{-2}  & 10.165617 & \sci{-2.444}{-2} & 10.165893 & \sci{-2.417}{-2} & 10.205030 & \sci{1.497}{-2} \\
100  & 10.192395 & \sci{2.337}{-3}  & 10.177827 & \sci{-1.223}{-2} & 10.178175 & \sci{-1.188}{-2} & 10.197625 & \sci{7.567}{-3} \\
500  & 10.188618 & \sci{-1.441}{-3} & 10.187610 & \sci{-2.448}{-3} & 10.187678 & \sci{-2.381}{-3} & 10.191585 & \sci{1.526}{-3} \\
1000 & 10.190664 & \sci{6.056}{-4}  & 10.188834 & \sci{-1.224}{-3} & 10.188869 & \sci{-1.189}{-3} & 10.190822 & \sci{7.640}{-4} \\
5000 & 10.190088 & \sci{2.944}{-5}  & 10.189814 & \sci{-2.448}{-4} & 10.189821 & \sci{-2.379}{-4} & 10.190211 & \sci{1.529}{-4} \\
BS   & 10.190058 &                  & 10.190058 &                  & 10.190058 &                  & 10.190058 &                 \\
\bottomrule
\end{tabular*}

\smallskip
\begin{minipage}{\textwidth}
\footnotesize\emph{Note}: \citet{joshi2009} prices are computed at the adjacent odd count $n + 1$, following the odd-step specification used for this benchmark.
\end{minipage}
\end{table}

Table~\ref{tab:phase-gap} tests the theorem at the coefficient level. For each WAND-panel case, $\widehat{A}_0$ and $\widehat{A}_1$ are estimated from a least-squares fit of the phase-separated scaled errors over the large-step grid described in Section~\ref{sec:design}. The fitted coefficients are compared individually with the predictions of Theorem~\ref{thm:expansion}, equation~\eqref{eq:A-eta}, including the bond- and stock-numeraire correction terms $\rho_B$ and $\rho_S$ derived in Appendix~\ref{app:numeraire-probs}. Their difference is compared with
\[
\Delta A = \frac{1}{2} S_0 \phi(d_1) \sigma\sqrt{T}.
\]
Across the eight parameter combinations, the maximum absolute residual among the two individual coefficient comparisons and the phase-gap comparison is $5.3 \times 10^{-8}$. Relative to the smallest predicted phase gap, approximately 0.2455, this discrepancy is below $2.2 \times 10^{-7}$. The estimated phase constants vary substantially across moneyness, volatility, and maturity, and may have different signs. Specifically, $\widehat{A}_0$ ranges from approximately $-0.841$ to $+0.177$, while $\widehat{A}_1$ is positive in all eight cases, ranging from approximately $0.290$ to $1.384$. The two phase constants have opposite signs in five of the eight cases. Their difference, however, is accurately described by the simple closed-form formula. This provides stronger numerical evidence than the phase-gap comparison alone: the individual coefficient comparisons test the $\rho_B$ and $\rho_S$ correction terms derived in Appendix~\ref{app:numeraire-probs}, whereas the phase-gap formula in Corollary~\ref{cor:phase-gap} is independent of these terms. Table~\ref{tab:phase-gap} therefore validates numerically both the full coefficient structure of Theorem~\ref{thm:expansion} and the simpler phase-gap identity.

\begin{table}[tbp]
\centering
\caption{\textbf{Phase-wise Constants and Phase Gap for GCRR-GC across the WAND Panel.} For $S_0 = 40$, $r = 0.06$, $K \in \{35, 45\}$, $\sigma \in \{0.20, 0.40\}$, and $T \in \{0.25, 0.50\}$, the estimated coefficients $\widehat{A}_\eta$ are obtained by least-squares fitting $n(C_n - C_{\BS}) \approx A_\eta + c_{1,\eta} n^{-1/2} + c_{2,\eta} n^{-1}$ at $n = b + \eta$, where $b \in \{1000, 2000, 5000, 10000, 20000, 50000, 100000\}$ and $\eta \in \{0, 1\}$, using 40-digit prices. Theoretical coefficients are calculated from equation~\eqref{eq:A-eta}, and the predicted phase gap from equation~\eqref{eq:phase-gap}. The maximum residual is the largest absolute difference among the two fitted-versus-theoretical coefficient comparisons and the phase-gap comparison.}
\label{tab:phase-gap}
\small
\setlength{\tabcolsep}{0pt}
\begin{tabular*}{\textwidth}{@{\extracolsep{\fill}} ccc rr rr rr r @{}}
\toprule
 & & & \multicolumn{2}{c}{Even phase} & \multicolumn{2}{c}{Odd phase} & \multicolumn{2}{c}{Phase gap} & \\
\cmidrule(lr){4-5} \cmidrule(lr){6-7} \cmidrule(lr){8-9}
$K$ & $\sigma$ & $T$ & $\widehat{A}_0$ & $A_0$~\eqref{eq:A-eta} & $\widehat{A}_1$ & $A_1$~\eqref{eq:A-eta} & $\widehat{A}_1 - \widehat{A}_0$ & $A_1 - A_0$~\eqref{eq:phase-gap} & Max resid. \\
\midrule
35 & 0.20 & 0.25 & $0.0441$  & $0.0441$  & $0.2896$ & $0.2896$ & $0.2455$ & $0.2455$ & \sci{4.8}{-8} \\
35 & 0.20 & 0.50 & $-0.1477$ & $-0.1477$ & $0.3838$ & $0.3838$ & $0.5315$ & $0.5315$ & \sci{4.7}{-8} \\
35 & 0.40 & 0.25 & $-0.3711$ & $-0.3711$ & $0.7478$ & $0.7478$ & $1.1189$ & $1.1189$ & \sci{4.4}{-8} \\
35 & 0.40 & 0.50 & $-0.7797$ & $-0.7797$ & $0.9623$ & $0.9623$ & $1.7420$ & $1.7420$ & \sci{5.3}{-8} \\
45 & 0.20 & 0.25 & $0.1774$  & $0.1774$  & $0.6721$ & $0.6721$ & $0.4947$ & $0.4947$ & \sci{4.4}{-8} \\
45 & 0.20 & 0.50 & $0.0002$  & $0.0002$  & $0.9701$ & $0.9701$ & $0.9700$ & $0.9700$ & \sci{3.7}{-8} \\
45 & 0.40 & 0.25 & $-0.4202$ & $-0.4202$ & $1.0445$ & $1.0445$ & $1.4648$ & $1.4648$ & \sci{4.2}{-8} \\
45 & 0.40 & 0.50 & $-0.8412$ & $-0.8412$ & $1.3836$ & $1.3836$ & $2.2248$ & $2.2248$ & \sci{5.1}{-8} \\
\bottomrule
\end{tabular*}
\end{table}

Table~\ref{tab:extrapolation} examines the consequences of phase-wise convergence for Richardson extrapolation. The raw even- and odd-phase errors are of order $1/n$, with opposite signs in both primary cases. In contrast, ordinary Richardson extrapolation using adjacent counts $n$ and $n + 1$ fails to converge to the Black--Scholes price: its error approaches the nonzero phase gap $\Delta A$, approximately 2.816 for $K = 105$ and 2.290 for $K = 95$. Relative to the raw even-phase error, the adjacent-extrapolation error is approximately 130 times ($K = 105$) and 94 times ($K = 95$) larger at $n = 50$, with the ratio increasing to order $10^4$ by $n = 5000$. The failure arises because adjacent counts belong to different phases and therefore have different leading coefficients.

Same-phase Richardson extrapolation, using $n$ and $n + 2$, eliminates the common $A_\eta/n$ term and exhibits substantially faster numerical convergence. Define the error
\[
e_n^{R,\mathrm{same}} = \frac{(n+2) C_{n+2} - n C_n}{2} - C_{\BS}.
\]
At $n = 1000$ and $n = 5000$, the scaled extrapolation errors $n^2 e_n^{R,\mathrm{same}}$ stabilize near $-0.086$ for $K = 105$ and $-0.100$ for $K = 95$, consistent with an observed second-order rate. Finally, applying the phase adjustment of Section~\ref{sec:extrapolation} before adjacent-count extrapolation restores convergence toward the Black--Scholes price, with errors of order $1/n$. The corresponding scaled errors approach approximately $+0.156$ and $-0.053$ for $K = 105$ and $K = 95$, respectively. Thus, phase adjustment removes the nonvanishing mixed-phase error without automatically producing the higher convergence rate observed for same-phase extrapolation. At $n = 5000$, the phase-adjusted error is approximately seven times smaller than the raw even-phase error for $K = 105$ and 23 times smaller for $K = 95$, but retains the same observed $1/n$ convergence order. Same-phase extrapolation is therefore the more effective acceleration method in these experiments.

\begin{table}[tbp]
\centering
\caption{\textbf{Extrapolation Errors for GCRR-GC European Calls.} For $S_0 = 100$, $T = 0.5$, $r = 0.06$, and $\sigma = 0.20$, raw errors are $C_n - C_{\BS}$ at the even count $n$ and $C_{n+1} - C_{\BS}$ at the adjacent odd count. Same-phase Richardson uses $[(n+2) C_{n+2} - n C_n]/2$, while adjacent Richardson uses $(n+1) C_{n+1} - n C_n$. The phase-adjusted column applies adjacent Richardson after $C_n^{\mathrm{PA}} = C_n - \eta \Delta A/n$, where $\Delta A = A_1 - A_0$ is given by Corollary~\ref{cor:phase-gap}. All prices and extrapolations are evaluated using 40-digit arithmetic. Panel (a): $K = 105$ (out of the money); panel (b): $K = 95$ (in the money).}
\label{tab:extrapolation}
\small
\setlength{\tabcolsep}{0pt}
\begin{tabular*}{\textwidth}{@{\extracolsep{\fill}} r rr rrr @{}}
\toprule
 & \multicolumn{2}{c}{Raw error} & \multicolumn{3}{c}{Richardson extrapolation error} \\
\cmidrule(lr){2-3} \cmidrule(l){4-6}
$n$ & Even, $n$ & Odd, $n + 1$ & Same phase & Adjacent & \begin{tabular}[b]{@{}r@{}}Adjacent,\\ phase-adjusted\end{tabular} \\
\midrule
\multicolumn{6}{@{}l}{\emph{Panel (a): $K = 105$ (out of the money)}} \\
\addlinespace[2pt]
50   & \sci{-2.196}{-2} & \sci{3.373}{-2} & \sci{-3.652}{-5} & $2.818$ & \sci{2.845}{-3} \\
100  & \sci{-1.099}{-2} & \sci{1.701}{-2} & \sci{-8.862}{-6} & $2.817$ & \sci{1.490}{-3} \\
500  & \sci{-2.199}{-3} & \sci{3.425}{-3} & \sci{-3.452}{-7} & $2.816$ & \sci{3.090}{-4} \\
1000 & \sci{-1.100}{-3} & \sci{1.714}{-3} & \sci{-8.600}{-8} & $2.816$ & \sci{1.552}{-4} \\
5000 & \sci{-2.200}{-4} & \sci{3.431}{-4} & \sci{-3.430}{-9} & $2.816$ & \sci{3.115}{-5} \\
\addlinespace
\multicolumn{6}{@{}l}{\emph{Panel (b): $K = 95$ (in the money)}} \\
\addlinespace[2pt]
50   & \sci{-2.444}{-2} & \sci{2.092}{-2} & \sci{-4.247}{-5} & $2.289$ & \sci{-1.273}{-3} \\
100  & \sci{-1.223}{-2} & \sci{1.056}{-2} & \sci{-1.034}{-5} & $2.290$ & \sci{-5.807}{-4} \\
500  & \sci{-2.448}{-3} & \sci{2.128}{-3} & \sci{-4.038}{-7} & $2.290$ & \sci{-1.070}{-4} \\
1000 & \sci{-1.224}{-3} & \sci{1.065}{-3} & \sci{-1.006}{-7} & $2.290$ & \sci{-5.294}{-5} \\
5000 & \sci{-2.448}{-4} & \sci{2.132}{-4} & \sci{-4.015}{-9} & $2.290$ & \sci{-1.050}{-5} \\
\bottomrule
\end{tabular*}
\end{table}

\begin{remark}[Theoretical extrapolation rates]\label{rem:extrapolation}
The phase-wise expansion in Theorem~\ref{thm:expansion} and Appendix~\ref{app:central-tail} implies
\[
\frac{(n+2) C_{n+2} - n C_n}{2} - C_{\BS} = -\frac{B_\eta}{n(n+2)} + O(n^{-3}).
\]
For even $n$, adjacent-count Richardson extrapolation instead has limiting error $A_1 - A_0$. Removing the leading phase difference gives an adjusted adjacent-count error $(B_1 - B_0)/n + O(n^{-2})$. The second-order same-phase rate and first-order phase-adjusted rate are therefore theoretical consequences of the complete expansions, rather than numerical conjectures. The results in Table~\ref{tab:extrapolation} confirm these predictions. The unadjusted even-phase strict digital is different: its central equality atom generates a genuine half-power error that is removed by the half-node convention.
\end{remark}

\subsection{Digital option evidence}\label{sec:digital-evidence}

The digital option experiments isolate the boundary convention that is invisible for vanilla options. Let
\[
D_{\BS} = e^{-rT} \Phi(d_2)
\]
be the Black--Scholes value of a unit cash-or-nothing call. Online Appendix Figure~\ref{fig:oa-strict} plots the signed strict-digital errors $D_{N,\eta}^{\str} - D_{\BS}$ separately for even and odd step counts. In the even phase, GCRR-GC has a terminal atom exactly at the strike $K$. The strict payoff excludes this atom, so its leading error contains the $O(n^{-1/2})$ central-mass term described in Section~\ref{sec:digitals}. At $n = 500$, the scaled even-phase errors $\sqrt{n}\,(D_{N,0}^{\str} - D_{\BS})$ are approximately $-0.343$ for $K = 95$ and $-0.378$ for $K = 105$, closely matching the theoretical coefficients $-e^{-rT}\phi(d_2)$ of $-0.341$ and $-0.379$, respectively. In the odd phase, the strike lies between the two central nodes and no equality atom exists; the strict digital therefore exhibits the ordinary $O(n^{-1})$ centered behavior. The corresponding scaled errors $n(D_{N,1}^{\str} - D_{\BS})$ approach approximately $+0.047$ for $K = 95$ and $-0.018$ for $K = 105$. Joshi's odd-step digital errors also decay at order $n^{-1}$, with corresponding coefficients of approximately $+0.061$ and $-0.019$, consistent with his asymptotic results. Figure~\ref{fig:oa-strict} displays both moneyness cases using separate vertical scales for the two phases, showing even-phase strict-digital errors that are roughly two orders of magnitude larger than their odd-phase counterparts.

The half-node digital does not alter the strike or the tree. It assigns one half of the even central atom to the upper tail, exactly as in the continuity correction of Section~\ref{sec:digitals}. Online Appendix Figure~\ref{fig:oa-halfnode} shows that the odd phase is unchanged because no equality atom exists for odd $n$, while the even-phase error is reduced sharply and returns to the $O(n^{-1})$ scale. At $n = 500$, the reported corrected even-phase errors are roughly two orders of magnitude smaller than the corresponding strict-digital errors. Specifically, the strict errors are approximately 196 times larger for $K = 95$ and 411 times larger for $K = 105$. After correction, the even-phase scaled errors $n(D_{N,0}^{\hn} - D_{\BS})$ approach approximately $-0.039$ and $+0.021$, respectively.

The half-node correction removes the leading boundary term but does not generally equalize the even- and odd-phase coefficients. Let $A_\eta^{D,\hn}$ denote the $n^{-1}$ coefficient of the half-node digital pricing error in phase $\eta$. Their difference, odd minus even, follows from Appendix~\ref{app:digital-symmetry}:
\[
A_1^{D,\hn} - A_0^{D,\hn} = \frac{1}{2} d_2 e^{-rT} \phi(d_2).
\]
The theoretical difference is approximately $+0.086$ for $K = 95$ and $-0.039$ for $K = 105$. These predictions agree with the numerical coefficients reported above: $+0.047 - (-0.039) = +0.086$ for $K = 95$, and $-0.018 - (+0.021) = -0.039$ for $K = 105$. Thus, the digital experiments provide a coefficient-level verification of the phase structure after boundary correction, in addition to confirming the removal of the leading boundary error. These digital results confirm that the leading $O(n^{-1/2})$ even-phase discrepancy is a payoff-boundary effect rather than a failure of the centered terminal distribution.

Taken together, the numerical results connect the model's geometry, asymptotic coefficients, and extrapolation behavior. Figures~\ref{fig:raw} and~\ref{fig:geometry} provide complementary controls: fixed-stretch GCRR illustrates that introducing a stretch parameter without centering does not eliminate irregular convergence, while Tian demonstrates that aligning the strike with a terminal node does not ensure a fixed central strike location. Figure~\ref{fig:scaled} identifies stable phase-wise pricing coefficients, and Table~\ref{tab:phase-gap} verifies both individual coefficients from Theorem~\ref{thm:expansion} and their closed-form difference in Corollary~\ref{cor:phase-gap}. Table~\ref{tab:extrapolation} demonstrates the practical consequence: unadjusted adjacent-count Richardson extrapolation retains a nonvanishing error equal asymptotically to $\Delta A$, whereas same-phase extrapolation exhibits numerical second-order convergence. The digital experiments establish that the leading $O(n^{-1/2})$ even-phase error arises from the payoff-boundary atom and is removed by the half-node correction, although distinct $n^{-1}$ phase coefficients remain. Finally, Online Appendix Table~\ref{tab:oa-rms} reproduces the published CRR and \citet{tian1999} benchmarks of \citet{chung2007}. The evidence therefore supports the value of GCRR-GC in controlling strike-location geometry and making its phase-dependent errors explicit and amenable to extrapolation, rather than in uniformly minimizing raw pricing errors.

%% file: sections/06-conclusion.tex
\section{Conclusion}\label{sec:conclusion}

The GCRR-GC model uses the stretch degree of freedom in a generalized CRR tree to control the terminal payoff boundary through a single parity-free geometric-center condition. For even step counts, the strike coincides with the central terminal node; for odd step counts, it lies at the geometric midpoint of the two central nodes. In both phases, the strict exercise region begins at the common integer threshold $j \geq N + 1$. The construction therefore preserves the standard two-state replication logic and the Black--Scholes diffusion limit while eliminating uncontrolled movement of the strike relative to the terminal lattice.

This common threshold yields an exact two-numeraire tail representation and a transparent phase-wise asymptotic expansion. Geometric centering removes the uncontrolled fractional strike-location cycle associated with sawtooth convergence, but it does not force the even- and odd-phase leading error coefficients to coincide. Their difference is explicit,
\[
A_1 - A_0 = \frac{1}{2} S_0 \phi(d_1) \sigma\sqrt{T} = \frac{1}{2} K e^{-rT} \phi(d_2) \sigma\sqrt{T}.
\]
The phase-gap identity provides a coefficient-level implementation check and a leading-order phase alignment. It also shows why numerical refinement should respect parity at the leading-coefficient level.

Digital options make the boundary effect especially transparent. In the even phase, the terminal atom at $S_T = K$ contributes an $O(n^{-1/2})$ term to the strict digital error, whereas no equality atom occurs in the odd phase. Assigning one half of the equality atom to the upper tail removes this leading boundary imbalance and restores $O(n^{-1})$ error in both phases, although the even- and odd-phase $n^{-1}$ coefficients generally remain different. Taken together, these results isolate terminal-grid geometry as a distinct source of finite-step error and provide a basis for extending geometric centering to other lattice problems.

The appendices are organized as follows. Appendix~\ref{app:geometry} establishes the geometry, probabilities, and exact valuation; Appendix~\ref{app:central-tail} derives the exact central-binomial integrals and expansions; Appendix~\ref{app:coefficients} proves the pricing coefficients and digital identities; Appendix~\ref{app:relations} establishes the relationship with GCRR-XPC and drift-centered models.

%% file: sections/07-statements.tex
\section*{Code availability}
The code that reproduces every table and figure is archived at
\url{https://doi.org/10.5281/zenodo.23866511} and maintained at
\url{https://github.com/daviddavilad/geometric-centering-gcrr}.

%% file: appendices/A-geometry.tex
\section{Geometry, probabilities, and exact pricing}\label{app:geometry}

\subsection{Proof of \texorpdfstring{Proposition~\ref{prop:gc}}{Proposition 2.1}}\label{app:proof-gc}

The central-node product is
\[
S_{n,N} S_{n,N+\eta} = S_0^2 (u_n d_n)^n.
\]
Thus~\eqref{eq:GC} is equivalent to
\[
K = S_0 (u_n d_n)^{n/2}.
\]
For the GCRR jumps,
\[
\log(u_n d_n) = \sigma\sqrt{T/n}\,\bigl(\lambda_n - \lambda_n^{-1}\bigr).
\]
Therefore~\eqref{eq:GC} is equivalent to
\[
\lambda_n - \lambda_n^{-1} = \frac{2\log(K/S_0)}{\sigma\sqrt{nT}} = \kappa_n.
\]
The function $f(\lambda) = \lambda - \lambda^{-1}$ is strictly increasing from $-\infty$ to $+\infty$ on $(0, \infty)$, so the positive solution is unique. Solving $\lambda^2 - \kappa_n \lambda - 1 = 0$ gives the stated root.

Under~\eqref{eq:GC},
\[
\frac{S_{n,j}}{K} = \frac{S_0 u_n^{j} d_n^{n-j}}{S_0 (u_n d_n)^{n/2}} = \left(\frac{u_n}{d_n}\right)^{j - n/2}.
\]
Because $(u_n/d_n) > 1$, $S_{n,j} > K$ if and only if $j > n/2 = N + \eta/2$, which is equivalent to $j \geq N + 1$ for either value of $\eta$.

Since $\kappa_n = O(n^{-1/2})$,
\[
\lambda_n = 1 + \frac{\kappa_n}{2} + \frac{\kappa_n^2}{8} + O(\kappa_n^4) = 1 + O(n^{-1/2}).
\]
Consequently, $\log u_n$ and $-\log d_n$ are both $O(n^{-1/2})$, whereas $rh = O(n^{-1})$. For all sufficiently large $n$, $d_n < e^{rh} < u_n$, which proves asymptotic admissibility.

\subsection{Exact centered jump representation}\label{app:jumps}

Let $x = \log(K/S_0)$. From
\[
\lambda_n - \lambda_n^{-1} = \frac{2x}{\sigma\sqrt{nT}}
\]
and
\[
\lambda_n + \lambda_n^{-1} = \sqrt{4 + \frac{4x^2}{\sigma^2 nT}},
\]
we obtain
\[
\frac{\log u_n + \log d_n}{2} = \frac{x}{n}
\]
and
\[
\frac{\log u_n - \log d_n}{2} = \sqrt{\frac{\sigma^2 T}{n} + \frac{x^2}{n^2}} = \delta_n.
\]
This proves~\eqref{eq:jumps}.

\subsection{Refined numeraire probabilities}\label{app:numeraire-probs}

Let
\[
R = rT, \qquad s = \sigma\sqrt{T}, \qquad x = \log(K/S_0), \qquad b = R - x,
\]
and define
\[
E = \frac{x^2}{2s^2} + \frac{s^2}{6}.
\]
The exact probability formulas are
\[
p_n^B = \frac{1}{2} + \frac{e^{b/n} - \cosh\delta_n}{2\sinh\delta_n},
\]
\[
p_n^S = \frac{1}{2} + \frac{\cosh\delta_n - e^{-b/n}}{2\sinh\delta_n}.
\]
Using
\[
\delta_n = \frac{s}{\sqrt{n}} + \frac{x^2}{2 s n^{3/2}} + O(n^{-5/2})
\]
and expanding numerator and denominator gives~\eqref{eq:prob-expansion}, with
\[
\rho_B = \frac{1}{s}\left[\frac{b^2 - x^2}{2} - \frac{s^4}{24} - \left(b - \frac{s^2}{2}\right) E\right],
\]
\[
\rho_S = \frac{1}{s}\left[\frac{x^2 - b^2}{2} + \frac{s^4}{24} - \left(b + \frac{s^2}{2}\right) E\right].
\]
The denominator is $n^{-1/2}$ times a series in integer powers of $n^{-1}$, while each numerator is a series in integer powers of $n^{-1}$. Hence $(p_n^B - 1/2)$ and $(p_n^S - 1/2)$ contain only the powers $n^{-1/2}, n^{-3/2}, \ldots$; in particular, there is no $n^{-1}$ term.

\subsection{Proof of \texorpdfstring{Proposition~\ref{prop:pricing}}{Proposition 3.1}}\label{app:proof-pricing}

By~\eqref{eq:threshold}, the payoff is zero for $j \leq N$ and equals $S_{n,j} - K$ for $j \geq N + 1$. Risk-neutral valuation therefore gives
\[
C_{N,\eta} = e^{-rT} \sum_{j=N+1}^{n} \binom{n}{j} (S_{n,j} - K) (p_n^B)^{j} (1 - p_n^B)^{n-j}.
\]
The strike component is $K e^{-rT} \Psi_{N,\eta}(p_n^B)$. For the stock component, use
\[
p_n^S = p_n^B u_n e^{-rh}, \qquad 1 - p_n^S = (1 - p_n^B) d_n e^{-rh}.
\]
It follows that
\[
e^{-rT} S_{n,j} (p_n^B)^{j} (1 - p_n^B)^{n-j} = S_0 (p_n^S)^{j} (1 - p_n^S)^{n-j}.
\]
Summing over the same exercise region proves~\eqref{eq:call}. Put--call parity gives the European put option formula.

%% file: appendices/B-central-tail.tex
\section{Exact central-binomial integrals and expansions}\label{app:central-tail}

\subsection{Exact central-tail identities}\label{app:central-identities}

Write $n = 2N + \eta$ with $\eta \in \{0, 1\}$. For $p \in (0, 1)$ let
\[
\Psi_{N,\eta}(p) = \sum_{j=N+1}^{2N+\eta} \binom{2N+\eta}{j} p^{j} (1-p)^{2N+\eta-j}.
\]
For the purpose of asymptotic expansion, introduce the half-node tail
\begin{equation}\label{eq:H-def}
H_{N,\eta}(p) = \Psi_{N,\eta}(p) + \frac{1 - \eta}{2} \binom{2N}{N} p^{N} (1-p)^{N}.
\end{equation}
Thus $H_{N,1} = \Psi_{N,1}$, while $H_{N,0}$ assigns half the central atom to each side. In either phase $H_{N,\eta}(1/2) = 1/2$ exactly. Put $z = 2\sqrt{n}\,(p - 1/2)$, so that $p = (1 + z/\sqrt{n})/2$. Differentiating the binomial-tail polynomial and the central atom yields the exact integral representations
\begin{equation}\label{eq:H-integral}
H_{N,\eta}(p) = \frac{1}{2} + \int_0^z f_{n,\eta}(v)\, dv,
\end{equation}
where, for even $n = 2N$,
\begin{equation}\label{eq:f-even}
f_{n,0}(v) = \frac{\sqrt{n}}{2} \binom{n}{n/2} 2^{-n} \left(1 - \frac{v^2}{n}\right)^{n/2 - 1},
\end{equation}
and, for odd $n = 2N + 1$,
\begin{equation}\label{eq:f-odd}
f_{n,1}(v) = \frac{\sqrt{n}}{2} \binom{n-1}{(n-1)/2} 2^{-(n-1)} \left(1 - \frac{v^2}{n}\right)^{(n-1)/2}.
\end{equation}
These identities hold whenever $|z| < \sqrt{n}$. For completeness, when $n = 2N$ the derivative of the strict tail is
\[
\frac{d}{dz} \Psi_{N,0}\!\left(\frac{1 + z/\sqrt{n}}{2}\right) = \frac{\sqrt{n}}{2} \binom{n}{n/2} 2^{-n} \left(1 - \frac{z^2}{n}\right)^{n/2 - 1} \left(1 + \frac{z}{\sqrt{n}}\right),
\]
whereas the derivative of half the central atom equals the negative of its additional term proportional to $z/\sqrt{n}$. Their sum is~\eqref{eq:f-even}. The odd identity follows by differentiating the binomial upper tail and using symmetry at $p = 1/2$. Note that \eqref{eq:H-integral}--\eqref{eq:f-odd} are exact finite-$n$ identities.

The half-node device does \textbf{not} alter the European call price in the even phase. Indeed, the central terminal stock price equals $K$, and the stock/bond change-of-numeraire identity gives
\begin{equation}\label{eq:atom-numeraire}
S_0 \binom{2N}{N} (p_n^S)^{N} (1 - p_n^S)^{N} = K e^{-rT} \binom{2N}{N} (p_n^B)^{N} (1 - p_n^B)^{N}.
\end{equation}
Hence the exact call representation may be written for both phases as
\begin{equation}\label{eq:call-H}
C_{N,\eta} = S_0 H_{N,\eta}(p_n^S) - K e^{-rT} H_{N,\eta}(p_n^B).
\end{equation}
For odd $n$, this is the original strict-tail formula. For even $n$, the added half-atom contributions cancel \emph{exactly} because the vanilla call payoff is zero at the strike. No modification of the pricing tree or payoff is required.

\subsection{Uniform central-tail expansion}\label{app:central-expansion}

Let $\phi$ and $\Phi$ denote the standard normal density and distribution function. The symmetric integral representation is related to the odd-step expansions of \citet{joshi2009,joshi2010}. Applying the central-binomial logarithmic expansion with rigorous remainder bounds in \citet[Section~2]{brent2021}, together with Taylor's formula for the remaining factor in~\eqref{eq:f-even} and~\eqref{eq:f-odd}, gives the following expansions uniformly for $z$ in any fixed compact interval.
\begin{equation}\label{eq:density-exp}
\begin{aligned}
f_{n,\eta}(z) &= \phi(z) \left[1 + \frac{q_{1,\eta}(z)}{n} + \frac{q_{2,\eta}(z)}{n^2} + O(n^{-3})\right], \\
q_{1,0}(z) &= z^2 - \frac{z^4}{4} - \frac{1}{4}, \\
q_{1,1}(z) &= \frac{z^2}{2} - \frac{z^4}{4} + \frac{1}{4},
\end{aligned}
\end{equation}
with second-order density polynomials
\begin{equation}\label{eq:q2}
\begin{aligned}
q_{2,0}(z) &= \frac{1}{32} - \frac{z^2}{4} + \frac{17 z^4}{16} - \frac{5 z^6}{12} + \frac{z^8}{32}, \\
q_{2,1}(z) &= \frac{1}{32} + \frac{z^2}{8} + \frac{5 z^4}{16} - \frac{7 z^6}{24} + \frac{z^8}{32}.
\end{aligned}
\end{equation}
Write $h = 1/n$ and $L_{n,\eta} = f_{n,\eta}(0)/\phi(0)$. Brent's result implies $\log L_{n,0} = -h/4 + O(h^3)$; the exact relation $L_{n,1} = \sqrt{n/(n-1)}\, L_{n-1,0}$ gives $\log L_{n,1} = h/4 + O(h^3)$. Consequently,
\[
\log \frac{f_{n,\eta}(z)}{\phi(z)} = h\, q_{1,\eta}(z) + h^2 \left(\frac{(2 - \eta) z^4}{4} - \frac{z^6}{6}\right) + O_M(h^3).
\]
The logarithmic Taylor remainder is uniform for $|z| \leq M$ once $n \geq 2M^2$ (and $n \geq 2$). Exponentiation yields~\eqref{eq:density-exp}--\eqref{eq:q2}, while integration over the bounded interval from zero to $z$ gives~\eqref{eq:H-exp} with the same order of remainder. Retaining additional terms in the central-binomial logarithmic expansion and in the elementary Taylor series establishes an expansion to every prescribed fixed order.

Now, integrating from zero to $z$ in~\eqref{eq:H-integral} gives
\begin{equation}\label{eq:H-exp}
H_{N,\eta}\!\left(\frac{1}{2} + \frac{z}{2\sqrt{n}}\right) = \Phi(z) + \frac{\phi(z) P_{1,\eta}(z)}{n} + \frac{\phi(z) P_{2,\eta}(z)}{n^2} + O(n^{-3}),
\end{equation}
where
\[
\begin{aligned}
P_{1,\eta}(z) &= \frac{z^3 + (2\eta - 1) z}{4}, \\
P_{2,0}(z) &= \frac{z\,(-3z^6 + 19z^4 - 7z^2 + 3)}{96}, \\
P_{2,1}(z) &= \frac{z\,(-3z^6 + 7z^4 + 5z^2 + 3)}{96}.
\end{aligned}
\]
In particular $P_{k,\eta}(0) = 0$, and $(\phi P_{k,\eta})' = \phi\, q_{k,\eta}$. The remainders are uniform for bounded $z$. These explicit formulas agree at order $n^{-1}$ with the former continuity-corrected tail expansion, but yield a stronger remainder and a complete phase-wise integer-power series.

\subsection{Application to the GCRR-GC probabilities and price}\label{app:central-application}

Put $h = 1/n$, $x = \log(K/S_0)$, $s = \sigma\sqrt{T}$, and $b = rT - x$. The GCRR-GC half-width is
\[
\delta_n = \sqrt{s^2 h + x^2 h^2}.
\]
Under the bond and stock numeraires, respectively, the exact probabilities are
\[
\begin{aligned}
p_n^B &= \frac{1}{2} + \frac{e^{bh} - \cosh\delta_n}{2\sinh\delta_n}, \\
p_n^S &= \frac{1}{2} + \frac{\cosh\delta_n - e^{-bh}}{2\sinh\delta_n}.
\end{aligned}
\]
Define $y_i(h) = 2h^{-1/2}(p_n^i - 1/2)$, $i \in \{B, S\}$. Because $\delta_n = \sqrt{h}\sqrt{s^2 + x^2 h}$, the numerator in each probability correction is $h$ times an analytic function of $h$, and $\sinh\delta_n$ is $\sqrt{h}$ times an analytic function of $h$ that is nonzero at $h = 0$. It follows that $y_i$ is analytic near zero and
\[
\begin{aligned}
y_B(h) &= d_2 + \rho_B h + \tau_B h^2 + O(h^3), \\
y_S(h) &= d_1 + \rho_S h + \tau_S h^2 + O(h^3),
\end{aligned}
\]
where $\rho_B, \rho_S$ are exactly those in Appendix~\ref{app:numeraire-probs} and $\tau_i = \frac{1}{2} y_i''(0)$ is determined without ambiguity by the displayed exact formulas. Inserting these analytic arguments in~\eqref{eq:H-exp} yields
\begin{multline*}
H_{N,\eta}(p_n^i) = \Phi(d_i) + \frac{\phi(d_i)}{n} \bigl[\rho_i + P_{1,\eta}(d_i)\bigr] \\
+ \frac{\phi(d_i)}{n^2} \left[\tau_i - \frac{d_i \rho_i^2}{2} + \rho_i q_{1,\eta}(d_i) + P_{2,\eta}(d_i)\right] + O(n^{-3}).
\end{multline*}
Here $(d_S, d_B) = (d_1, d_2)$. By~\eqref{eq:call-H} and the Black--Scholes density identity $S_0 \phi(d_1) = K e^{-rT} \phi(d_2)$, the call therefore has the expansion asserted in Theorem~\ref{thm:expansion}. Its second coefficient is explicitly
\begin{equation}\label{eq:B-eta}
\begin{aligned}
B_\eta ={}& S_0 \phi(d_1) \left[\tau_S - \frac{d_1 \rho_S^2}{2} + \rho_S q_{1,\eta}(d_1) + P_{2,\eta}(d_1)\right] \\
&- K e^{-rT} \phi(d_2) \left[\tau_B - \frac{d_2 \rho_B^2}{2} + \rho_B q_{1,\eta}(d_2) + P_{2,\eta}(d_2)\right].
\end{aligned}
\end{equation}
For every fixed integer $m$, the complete Stirling and logarithmic expansions establish an analogous expansion through $n^{-m}$ with remainder $O(n^{-m-1})$. Uniformity holds over compact sets of model parameters with $S_0, K, T, \sigma > 0$ bounded away from zero. It follows, by applying the expansion through third order and noting that $n$ and $n + 2$ remain in the same phase, that
\begin{equation}\label{eq:same-phase}
\frac{(n+2) C_{n+2} - n C_n}{2} = C_{\BS} - \frac{B_\eta}{n(n+2)} + O(n^{-3}).
\end{equation}
For even $n$, the adjacent extrapolation and phase-adjusted adjacent extrapolation identities in Section~\ref{sec:extrapolation} follow by combining the even and odd expansions. The same analysis shows that half-node digital calls in either phase have first-order error, whereas the even strict digital retains its leading negative atom term $-e^{-rT}\phi(d_2)/\sqrt{n}$. Finally,
\begin{equation}\label{eq:hn-gap}
A_1^{D,\hn} - A_0^{D,\hn} = \frac{1}{2} d_2 e^{-rT} \phi(d_2).
\end{equation}

%% file: appendices/C-coefficients.tex
\section{Price coefficient, phase gap, and digital symmetry}\label{app:coefficients}

\subsection{Proof of \texorpdfstring{Theorem~\ref{thm:expansion}}{Theorem 3.2}}\label{app:proof-thm32}

Apply the complete half-node-tail expansion of Appendix~\ref{app:central-tail} to the two numeraire probabilities in~\eqref{eq:call}, using the exact cancellation of even-phase half atoms in~\eqref{eq:atom-numeraire}. The leading terms give $C_{\BS}$. The $n^{-1}$ coefficient is
\[
S_0 \phi(d_1) \left[\rho_S + \frac{d_1^3}{4} + \frac{2\eta - 1}{4} d_1\right] - K e^{-rT} \phi(d_2) \left[\rho_B + \frac{d_2^3}{4} + \frac{2\eta - 1}{4} d_2\right].
\]
The identity $S_0 \phi(d_1) = K e^{-rT} \phi(d_2)$ reduces this expression to equation~\eqref{eq:A-eta}. The $n^{-2}$ coefficient is~\eqref{eq:B-eta}, and the $O(n^{-3})$ remainder and complete phase-wise expansion follow from Appendix~\ref{app:central-tail}. This proves Theorem~\ref{thm:expansion}.

\subsection{Proof of \texorpdfstring{Corollary~\ref{cor:phase-gap}}{Corollary 3.3}}\label{app:proof-cor33}

The terms $(\rho_S - \rho_B)$ and $(d_1^3 - d_2^3)/4$ do not depend on $\eta$. Subtracting $A_0$ from $A_1$ therefore gives
\[
A_1 - A_0 = S_0 \phi(d_1) \frac{d_1 - d_2}{2}.
\]
Since $(d_1 - d_2) = \sigma\sqrt{T}$, the first equality in~\eqref{eq:phase-gap} follows. The second equality follows from~\eqref{eq:density-identity}.

\subsection{Digital symmetry}\label{app:digital-symmetry}

When $\eta = 1$, a $\mathrm{Bin}(2N + 1, 1/2)$ distribution has no central atom, and symmetry gives
\[
\Psi_{N,1}(1/2) = \frac{1}{2}.
\]
When $\eta = 0$,
\[
\Psi_{N,0}(1/2) = \frac{1}{2} - \frac{1}{2} \binom{2N}{N} 2^{-2N}.
\]
Adding half of the central atom, as in~\eqref{eq:hn-tail}, gives~\eqref{eq:hn-half}. The central-binomial estimate~\eqref{eq:central-atom} follows from the expansion in \citet[Section~2]{brent2021}. The same estimate combined with the expansion of $\log(1 - z^2/n)$ gives the uniform central-atom approximation used below. The half-node digital is the arithmetic average of the strict and weak digital contracts at finite $n$; they all converge to the same Black--Scholes value.

Furthermore, to make the conclusion of Section~\ref{sec:digitals} rigorous, we present the following asymptotic calculation. For a general probability, $p_n(a, \rho) = \frac{1}{2} + \frac{a}{2\sqrt{n}} + \frac{\rho}{2 n^{3/2}} + O(n^{-5/2})$, and $n = 2N$, define the central atom
\[
M_n(a, \rho) = \binom{n}{n/2} \bigl[p_n(a, \rho)\bigr]^{n/2} \bigl[1 - p_n(a, \rho)\bigr]^{n/2}.
\]
Since
\[
\binom{n}{n/2} 2^{-n} = \sqrt{\frac{2}{\pi n}} \bigl(1 + O(n^{-1})\bigr)
\]
and
\[
4 p_n(a, \rho) \bigl[1 - p_n(a, \rho)\bigr] = 1 - \frac{a^2}{n} + O(n^{-2}),
\]
we obtain
\[
M_n(a, \rho) = \frac{2\phi(a)}{\sqrt{n}} + O(n^{-3/2}).
\]
Therefore, the half-node correction contributes
\[
\frac{1}{2} M_n(a, \rho) = \frac{\phi(a)}{\sqrt{n}} + O(n^{-3/2}),
\]
which cancels the even-phase $-\phi(a)/\sqrt{n}$ term in Equation~\eqref{eq:tail-expansion}.

Consequently,
\[
\Psi_{N,0}^{\hn}\bigl(p_n(a, \rho)\bigr) = \Phi(a) + \frac{1}{n} \left[\rho + \frac{a^3}{4} - \frac{a}{4}\right] \phi(a) + O(n^{-3/2}),
\]
whereas for odd $n$,
\[
\Psi_{N,1}^{\hn}\bigl(p_n(a, \rho)\bigr) = \Psi_{N,1}\bigl(p_n(a, \rho)\bigr) = \Phi(a) + \frac{1}{n} \left[\rho + \frac{a^3}{4} + \frac{a}{4}\right] \phi(a) + O(n^{-3/2}).
\]
Setting $(a, \rho) = (d_2, \rho_B)$ proves that both half-node digital phases have $O(n^{-1})$ error. It also reveals an important nuance: the half-node correction removes the leading $O(n^{-1/2})$ asymmetry, but it does not make the even and odd $n^{-1}$ coefficients identical. Therefore, the half-node correction only removes the leading boundary imbalance between the two phases.

The exact integral argument in Appendix~\ref{app:central-tail} supplies a direct interpretation of the two digital phase constants. The half-node even tail has order-$n^{-1}$ correction $\bigl[\rho_B + (d_2^3 - d_2)/4\bigr] \phi(d_2)$, whereas the odd strict tail has $\bigl[\rho_B + (d_2^3 + d_2)/4\bigr] \phi(d_2)$. Multiplying by the cash-discount factor $e^{-rT}$ and subtracting proves~\eqref{eq:hn-gap}. The uncorrected even strict digital differs from the half-node digital by one half of the central atom, and consequently retains its negative $n^{-1/2}$ leading error.

%% file: appendices/D-relations.tex
\section{Relation to GCRR-XPC and drift-centered trees}\label{app:relations}

\subsection{Exact extension of even-step GCRR-XPC}\label{app:xpc}

\begin{proposition}[Exact even-step identity]\label{prop:xpc}
For each even step count $n = 2N$ for which the risk-neutral probabilities are admissible, the GCRR-GC tree is exactly the GCRR-XPC center-node tree of \citet{chung2007}, including its up and down factors, risk-neutral probabilities, terminal prices, and European option values.
\end{proposition}

\begin{proof}
The GCRR jump pair is
\[
u_n = e^{\lambda_n \sigma\sqrt{T/n}}, \qquad d_n = e^{-\sigma\sqrt{T/n}/\lambda_n}, \qquad \lambda_n > 0.
\]
When $n = 2N$, the GCRR-GC condition $K^2 = S_{n,N}^2$ is equivalent to
\[
K = S_{n,N} = S_0 (u_n d_n)^{n/2}.
\]
This is exactly the even-step central-node condition imposed in GCRR-XPC. Taking logarithms reduces either condition to
\[
\lambda_n - \lambda_n^{-1} = \frac{2\log(K/S_0)}{\sigma\sqrt{nT}}.
\]
The map $\lambda \mapsto \lambda - \lambda^{-1}$ is strictly increasing on $(0, \infty)$ and covers the real line. Hence the same unique positive stretch solves both constructions. Their jumps and, under the common no-arbitrage equation, their risk-neutral probabilities coincide; consequently, all terminal distributions and payoffs coincide.
\end{proof}

This proposition establishes a precise sense in which GCRR-GC is an extension of GCRR-XPC: it preserves the earlier even-step model exactly while supplying an odd-step specification and a unified asymptotic analysis within the same reciprocal-stretch family.

\subsection{Reparameterization of Joshi's centered lattice}\label{app:joshi}

Write $x = \log(K/S_0)$ and $s = \sigma\sqrt{T}$. Let $J^{\mathrm{ext}}$ denote the binomial parameterization
\begin{equation}\label{eq:joshi-ext}
\log u_n^{J} = \frac{x}{n} + \frac{s}{\sqrt{n}}, \qquad \log d_n^{J} = \frac{x}{n} - \frac{s}{\sqrt{n}},
\end{equation}
with its risk-neutral probability determined by the usual no-arbitrage equation. For odd $n$, this is \citeauthor{joshi2009}'s \citeyearpar{joshi2009} centered tree. We use ``extension'' solely to denote applying the same algebraic formula at even $n$; Joshi's asymptotic theorem concerns odd step counts.

\begin{proposition}[Exact effective-volatility correspondence]\label{prop:sigma-eff}
For every admissible $n$ and fixed $S_0, K, r, T, \sigma$, the GCRR-GC tree has exactly the same terminal stock-price distribution and risk-neutral option prices as the parameterization~\eqref{eq:joshi-ext} with the numerical half-width parameter replaced by
\begin{equation}\label{eq:sigma-eff}
\sigma_n^{\mathrm{eff}} = \sqrt{\sigma^2 + \frac{x^2}{nT}}.
\end{equation}
In particular,
\begin{equation}\label{eq:gc-joshi-price}
C_n^{\mathrm{GC}}(S_0, K, r, T, \sigma) = C_n^{J,\mathrm{ext}}(S_0, K, r, T, \sigma_n^{\mathrm{eff}}).
\end{equation}
\end{proposition}

\begin{proof}
Equation~\eqref{eq:jumps} of the main paper gives
\[
\log u_n^{\mathrm{GC}} = \frac{x}{n} + \sqrt{\frac{\sigma^2 T}{n} + \frac{x^2}{n^2}}, \qquad \log d_n^{\mathrm{GC}} = \frac{x}{n} - \sqrt{\frac{\sigma^2 T}{n} + \frac{x^2}{n^2}}.
\]
By~\eqref{eq:sigma-eff}, the square-root half-width equals $\sigma_n^{\mathrm{eff}} \sqrt{T/n}$. Thus both jump factors agree exactly with~\eqref{eq:joshi-ext} evaluated at $\sigma_n^{\mathrm{eff}}$. Since both schemes impose the same one-period risk-neutral expected stock return $e^{rT/n}$, their probabilities agree as well, proving the claimed distributional and pricing identities.
\end{proof}

The quantity $\sigma_n^{\mathrm{eff}}$ is a finite-grid spacing parameter, not a changed economic volatility assumption. It tends to $\sigma$, and the two constructions generally differ at any fixed non-at-the-money $n$. Their common odd-step log-midpoint geometry does not mean their finite-step option prices are equal.

\subsection{Coefficient shift, phase-gap invariance, and scope}\label{app:gap-invariance}

\begin{proposition}[Vega shift and common phase gap]\label{prop:vega-shift}
Let $A_\eta^{\mathrm{GC}}$ and $A_\eta^{J,\mathrm{ext}}$ be the leading $n^{-1}$ call-price error coefficients of the two parameterizations at the same step count and phase, evaluated against $C_{\BS}(\sigma)$. Then
\begin{equation}\label{eq:vega-shift}
A_\eta^{\mathrm{GC}} - A_\eta^{J,\mathrm{ext}} = \frac{x^2}{2\sigma T}\, \frac{\partial C_{\BS}}{\partial \sigma} = \frac{S_0 \phi(d_1) x^2}{2\sigma\sqrt{T}}, \qquad \eta = 0, 1.
\end{equation}
Consequently,
\begin{equation}\label{eq:common-gap}
A_1^{\mathrm{GC}} - A_0^{\mathrm{GC}} = A_1^{J,\mathrm{ext}} - A_0^{J,\mathrm{ext}} = \frac{1}{2} S_0 \phi(d_1) \sigma\sqrt{T}.
\end{equation}
\end{proposition}

\begin{proof}
From~\eqref{eq:sigma-eff},
\[
\sigma_n^{\mathrm{eff}} = \sigma + \frac{x^2}{2\sigma T n} + O(n^{-2}).
\]
The central-tail integral argument of Appendix~\ref{app:central-tail} applies equally to~\eqref{eq:joshi-ext}, because its numeraire probabilities have normalized arguments that possess expansions in integer powers of $n^{-1}$. Therefore, for either fixed phase, $C_n^{J,\mathrm{ext}}(v) = C_{\BS}(v) + A_\eta^{J,\mathrm{ext}}(v)/n + O(n^{-2})$, uniformly for $v$ near $\sigma$, with the coefficient function smooth there. Substitute $v = \sigma_n^{\mathrm{eff}}$ and use~\eqref{eq:gc-joshi-price}. A Taylor expansion of $C_{\BS}$ gives~\eqref{eq:vega-shift}, since Black--Scholes Vega is $S_0 \phi(d_1) \sqrt{T}$. The added coefficient is independent of $\eta$ and hence cancels from its odd-minus-even difference. Finally,~\eqref{eq:H-exp} applied to~\eqref{eq:joshi-ext} shows that the two centered phases have the same $\rho_B$ and $\rho_S$ coefficients and differ only in $P_{1,\eta}$. Their coefficient gap is therefore $\frac{1}{2} S_0 \phi(d_1) (d_1 - d_2)$, which equals the final expression in~\eqref{eq:common-gap}.
\end{proof}

The coefficient identity compares Joshi and GCRR-GC at the same $n$. The numerical convention of evaluating Joshi's odd-only benchmark at $n + 1$ when another model is displayed at an even count is valid for an accuracy table, but must not be used to infer a same-$n$ coefficient identity.

\begin{remark}[A precise boundary to phase-gap universality]\label{rem:gap-boundary}
Centering the terminal lattice does not, by itself, impose the same phase-gap formula for every centered binomial model. For instance, consider a risk-neutral centered family with
\[
\begin{gathered}
\log u_{n,\eta} = \frac{x}{n} + w_{n,\eta}, \qquad \log d_{n,\eta} = \frac{x}{n} - w_{n,\eta}, \\
w_{n,\eta} = \frac{s}{\sqrt{n}} + \frac{c_\eta}{n^{3/2}} + O(n^{-5/2}), \qquad s = \sigma\sqrt{T},
\end{gathered}
\]
where the expansion is sufficiently smooth to apply Appendix~\ref{app:central-tail} along each phase. Reparameterization as a centered tree with finite-grid volatility $\sigma + c_\eta/(\sqrt{T} n) + O(n^{-2})$ yields
\begin{equation}\label{eq:general-gap}
A_1 - A_0 = S_0 \phi(d_1) \left[\frac{s}{2} + c_1 - c_0\right].
\end{equation}
Thus~\eqref{eq:common-gap} is shared by centered families whose $n^{-3/2}$ half-width correction is parity independent, including the GCRR-GC family ($c_0 = c_1 = x^2/(2s)$) and the extension of Joshi's parameterization ($c_0 = c_1 = 0$). Within the class described in~\eqref{eq:general-gap}, the leading phase gap coincides with~\eqref{eq:common-gap} if and only if $c_0 = c_1$. It vanishes if and only if $c_1 - c_0 = -s/2$. Geometric centering alone does not impose either restriction.
\end{remark}

%% file: appendices/OA-online-appendix.tex
\setcounter{section}{0}
\setcounter{figure}{0}
\setcounter{table}{0}
\setcounter{equation}{0}
\renewcommand{\thesection}{OA.\arabic{section}}
\renewcommand{\thefigure}{OA.\arabic{figure}}
\renewcommand{\thetable}{OA.\arabic{table}}
\renewcommand{\theequation}{OA.\arabic{equation}}
\renewcommand{\theHsection}{OA.\arabic{section}}
\renewcommand{\theHfigure}{OA.\arabic{figure}}
\renewcommand{\theHtable}{OA.\arabic{table}}
\renewcommand{\theHequation}{OA.\arabic{equation}}

\begin{center}
{\large\bfseries Online Appendix for}\\[2pt]
{\large\bfseries ``Geometric Centering in Generalized Cox--Ross--Rubinstein Trees''}\\[8pt]
Hsuan-Chi Chen and David D\'avila\\[2pt]
November 2026
\end{center}

This Online Appendix supplements the numerical evidence in Section~\ref{sec:numerical} of the main paper. It presents the digital-option pricing figures discussed in Section~\ref{sec:digital-evidence}, root-mean-square pricing errors across the WAND parameter panel introduced in Section~\ref{sec:design}, and documentation of the accompanying numerical implementation and reproducibility procedures.

\section{Digital option figures}\label{oa:digital}

\begin{figure}[tbp]
\centering
\begin{subfigure}{\textwidth}
  \centering
  \includegraphics[width=\textwidth]{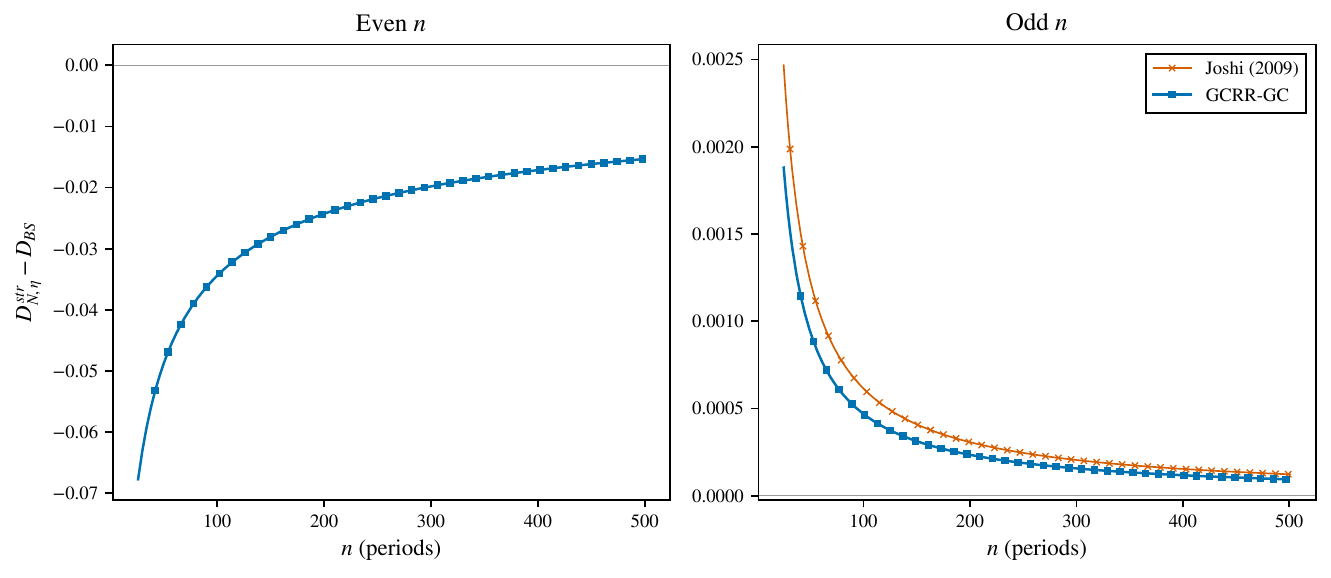}
  \caption{$K = 95$ (in the money)}\label{fig:oa-strict-itm}
\end{subfigure}

\medskip
\begin{subfigure}{\textwidth}
  \centering
  \includegraphics[width=\textwidth]{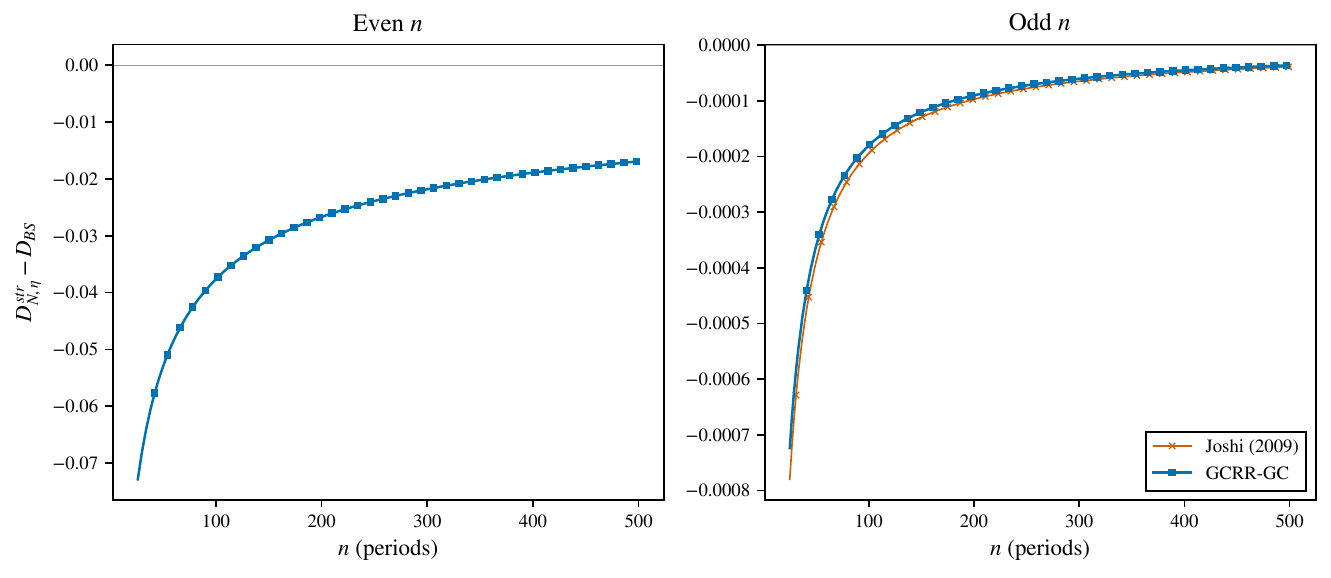}
  \caption{$K = 105$ (out of the money)}\label{fig:oa-strict-otm}
\end{subfigure}
\caption{\textbf{Strict Digital Option Pricing Errors.} Signed errors $D_{N,\eta}^{\str} - D_{\BS}$ for GCRR-GC and \citet{joshi2009}, with $S_0 = 100$, $r = 0.06$, $\sigma = 0.20$, $T = 0.5$, and $25 \leq n \leq 500$. Panel (a): $K = 95$ (in the money); panel (b): $K = 105$ (out of the money). Each panel displays even step counts on the left and odd step counts on the right, with separate vertical scales. GCRR-GC is shown in both phases, whereas Joshi appears only in the odd-phase subplot. The even-phase GCRR-GC errors exhibit the leading $O(n^{-1/2})$ boundary effect associated with exclusion of the strike-aligned terminal atom, while the odd-phase errors decay at order $O(n^{-1})$.}
\label{fig:oa-strict}
\end{figure}

\begin{figure}[tbp]
\centering
\begin{subfigure}{\textwidth}
  \centering
  \includegraphics[width=\textwidth]{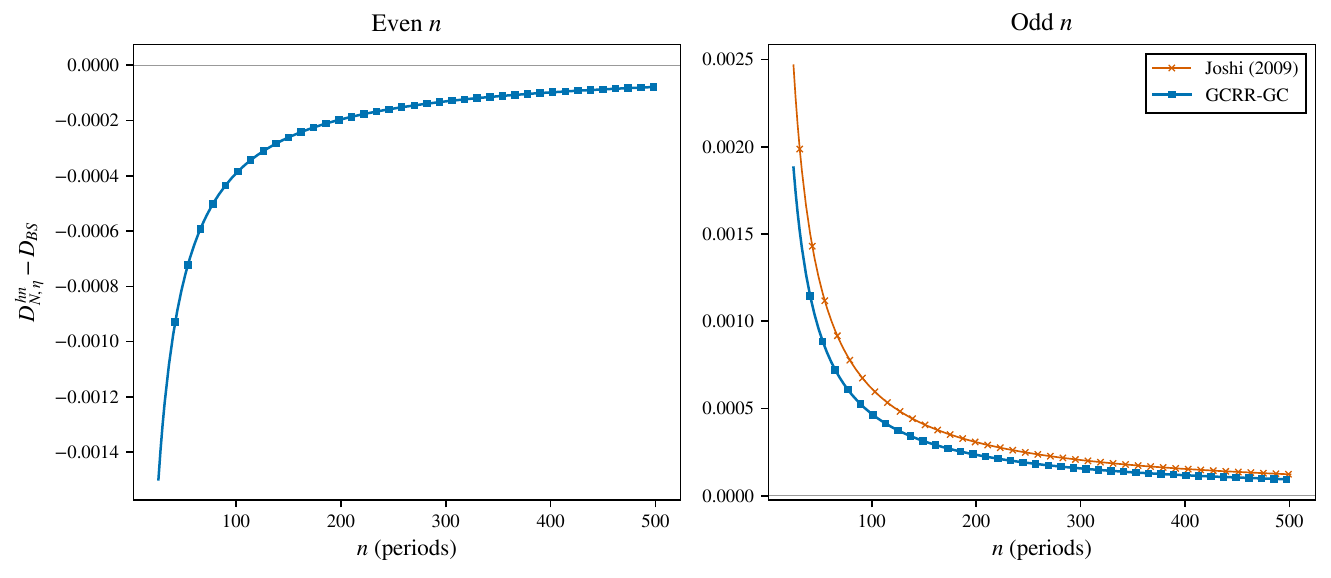}
  \caption{$K = 95$ (in the money)}\label{fig:oa-halfnode-itm}
\end{subfigure}

\medskip
\begin{subfigure}{\textwidth}
  \centering
  \includegraphics[width=\textwidth]{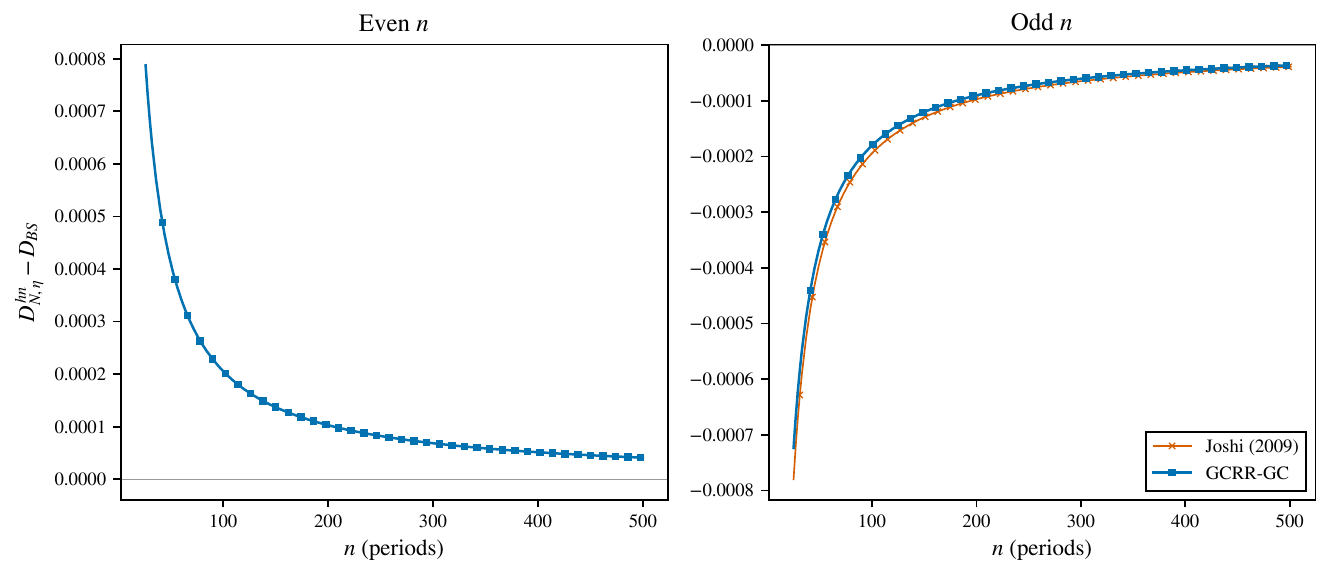}
  \caption{$K = 105$ (out of the money)}\label{fig:oa-halfnode-otm}
\end{subfigure}
\caption{\textbf{Half-node Digital Option Pricing Errors.} Signed errors $D_{N,\eta}^{\hn} - D_{\BS}$ for GCRR-GC and \citet{joshi2009}, using the same parameters, step-count range, and panel arrangement as Figure~\ref{fig:oa-strict}. Panel (a): $K = 95$ (in the money); panel (b): $K = 105$ (out of the money). Each panel displays even step counts on the left and odd step counts on the right, with separate vertical scales. Joshi appears only in the odd-phase subplot. The half-node convention assigns one half of the strike-aligned central atom to the upper tail for even step counts, removing the leading $O(n^{-1/2})$ boundary error and restoring $O(n^{-1})$ convergence. Odd-phase prices are identical to those in Figure~\ref{fig:oa-strict} because no terminal node coincides with the strike. The corrected even- and odd-phase errors retain distinct $n^{-1}$ coefficients.}
\label{fig:oa-halfnode}
\end{figure}

Figures~\ref{fig:oa-strict} and~\ref{fig:oa-halfnode} illustrate the phase-dependent digital pricing errors discussed in Section~\ref{sec:digital-evidence}. Under the strict payoff convention, the even-phase error has a leading $O(n^{-1/2})$ term, whereas the odd-phase error is $O(n^{-1})$; the half-node correction removes the leading even-phase boundary term and restores $O(n^{-1})$ convergence.

\section{RMS pricing errors across the WAND panel}\label{oa:rms}

The robustness comparison uses the eight WAND-style parameter combinations specified in Section~\ref{sec:design}, with $S_0 = 40$, $r = 0.06$, two strikes, two volatilities, and two maturities. For each step count, Panel A of Table~\ref{tab:oa-rms} reports the root-mean-square (RMS) of the absolute European call pricing errors across these eight cases; Joshi's benchmark is evaluated at the adjacent odd count $n + 1$. Panel B reports the corresponding values from \citet[Table~3]{chung2007}, whose WAND and EFB columns are the CRR and \citet{tian1999} trees, respectively. Our CRR and \citet{tian1999} RMS errors reproduce these published values to all three reported significant figures at every step count, and for the $K = 95$ case of Section~\ref{sec:numerical}, which \citet[Table~2]{chung2007} also report, our CRR and Tian prices match theirs to six decimals. Our GCRR-GC errors, by contrast, lie 0.2--0.3\% above the published GCRR-XPC values at every step count, and our even-phase prices for $K = 95$ differ from their GCRR-XPC prices by approximately $0.0046/n$. We have not identified the source of this small systematic difference. Our GCRR-GC tree places the strike exactly on the central terminal node for even $n$ and, by Proposition~\ref{prop:xpc}, coincides with GCRR-XPC. Its even-phase constants agree with equation~\eqref{eq:A-eta} to within $5.3 \times 10^{-8}$ (Table~\ref{tab:phase-gap}).

\begin{table}[tbp]
\centering
\caption{\textbf{Root-mean-square Pricing Errors across the WAND Panel.} RMS European call pricing errors for CRR, GCRR-GC, \citet{tian1999}, and \citet{joshi2009}, with $S_0 = 40$, $r = 0.06$, $K \in \{35, 45\}$, $\sigma \in \{0.20, 0.40\}$, and $T \in \{0.25, 0.50\}$. Errors are computed across all eight parameter combinations at each reported step count. Panel A reports the values computed in this paper; Panel B reports the published values of \citet[Table~3]{chung2007}, in which the WAND and EFB columns correspond to the CRR and \citet{tian1999} trees.}
\label{tab:oa-rms}
\small
\setlength{\tabcolsep}{0pt}
\begin{tabular*}{0.8\textwidth}{@{\extracolsep{\fill}} r rrrr @{}}
\toprule
$n$ & CRR & GCRR-GC & \citet{tian1999} & \citet{joshi2009} \\
\midrule
\multicolumn{5}{@{}l}{\emph{Panel A: This paper}} \\
\addlinespace[2pt]
50   & \sci{9.955}{-3} & \sci{9.174}{-3} & \sci{1.421}{-2} & \sci{9.292}{-3} \\
100  & \sci{3.965}{-3} & \sci{4.588}{-3} & \sci{7.192}{-3} & \sci{4.690}{-3} \\
500  & \sci{8.660}{-4} & \sci{9.178}{-4} & \sci{1.465}{-3} & \sci{9.452}{-4} \\
1000 & \sci{4.983}{-4} & \sci{4.589}{-4} & \sci{7.302}{-4} & \sci{4.731}{-4} \\
5000 & \sci{6.862}{-5} & \sci{9.179}{-5} & \sci{1.457}{-4} & \sci{9.468}{-5} \\
\addlinespace
\multicolumn{5}{@{}l}{\emph{Panel B: \citet[Table~3]{chung2007}}} \\
\addlinespace[2pt]
     & WAND            & GCRR-XPC        & EFB             & ---    \\
50   & \sci{9.96}{-3}  & \sci{9.15}{-3}  & \sci{1.42}{-2}  & ---    \\
100  & \sci{3.96}{-3}  & \sci{4.58}{-3}  & \sci{7.19}{-3}  & ---    \\
500  & \sci{8.66}{-4}  & \sci{9.15}{-4}  & \sci{1.46}{-3}  & ---    \\
1000 & \sci{4.98}{-4}  & \sci{4.58}{-4}  & \sci{7.30}{-4}  & ---    \\
5000 & \sci{6.86}{-5}  & \sci{9.15}{-5}  & \sci{1.46}{-4}  & ---    \\
\bottomrule
\end{tabular*}

\smallskip
\begin{minipage}{0.8\textwidth}
\footnotesize\emph{Note:} \citet{joshi2009} values use prices computed at the adjacent odd count $n + 1$, following the odd-step specification of this benchmark. Panel B values are reported to three significant figures, as published.
\end{minipage}
\end{table}

\section{Code and reproducibility}\label{oa:code}

The accompanying Python library implements GCRR-GC and five benchmark binomial tree parameterizations, provides numerical checks of the paper's closed-form theoretical results, and regenerates every table and figure in the main paper and Online Appendix. The implementation uses deterministic numerical procedures and requires no proprietary datasets.

\subsection{Repository and archived release}\label{oa:repo}

The complete source code, test suite, numerical verification scripts, and reproduction instructions are available at:
\begin{itemize}
\item Repository: \url{https://github.com/daviddavilad/geometric-centering-gcrr}
\item Archived release (v1.0.0): \url{https://doi.org/10.5281/zenodo.23866511}
\item License: MIT
\end{itemize}
The implementation requires Python 3.11 or later and uv for dependency management. The archived Zenodo release provides a versioned reference for the implementation associated with the paper.

\subsection{Reproducing the results}\label{oa:reproduce}

After installing Python and uv, the full numerical results can be reproduced by executing the following commands from a terminal:
\begin{quote}
\begin{verbatim}
git clone https://github.com/daviddavilad/geometric-centering-gcrr.git
cd geometric-centering-gcrr
./reproduce.sh
\end{verbatim}
\end{quote}
The reproduction script installs the locked dependencies, runs the complete test suite of 131 tests, and regenerates all tables, figures, and numerical verification outputs. The procedure takes approximately 30 seconds on a desktop computer. Continuous integration checks code formatting and style and executes the tests on Linux and macOS with Python 3.11 and 3.12.

\subsection{Paper outputs}\label{oa:outputs}

Table~\ref{tab:oa-scripts} identifies the scripts used to generate the numerical results and their corresponding output files.

\begin{table}[htbp]
\centering
\caption{\textbf{Reproduction Scripts and Output Files for the Main Paper and Online Appendix.}}
\label{tab:oa-scripts}
\small
\setlength{\tabcolsep}{4pt}
\begin{tabular}{@{}lll@{}}
\toprule
Paper item & Script (in \texttt{scripts/}) & Output \\
\midrule
Table~\ref{tab:main}          & \texttt{table\_1\_main.py}          & \texttt{table\_1\_main.\{csv,md\}} \\
Table~\ref{tab:phase-gap}     & \texttt{table\_2\_phase\_gap.py}     & \texttt{table\_2\_phase\_gap.\{csv,md\}} \\
Table~\ref{tab:extrapolation} & \texttt{table\_3\_extrapolation.py}  & \texttt{table\_3\_extrapolation.\{csv,md\}} \\
Table~\ref{tab:oa-rms}        & \begin{tabular}[t]{@{}l@{}}\texttt{wand\_robustness\_data.py},\\ then \texttt{table\_oa1\_rms.py}\end{tabular} & \texttt{table\_oa1\_rms.\{csv,md\}} \\
Figure~\ref{fig:raw}          & \texttt{figure\_raw\_errors.py}      & \texttt{raw\_errors\_\{itm,otm\}} \\
Figure~\ref{fig:scaled}       & \texttt{figure\_scaled\_errors.py}   & \texttt{scaled\_errors\_\{itm,otm\}} \\
Figure~\ref{fig:geometry}     & \texttt{figure\_delta\_and\_threshold.py} & \texttt{delta\_and\_threshold} \\
Figure~\ref{fig:oa-strict}    & \texttt{figure\_digital\_errors.py}  & \texttt{digital\_errors\_\{itm,otm\}} \\
Figure~\ref{fig:oa-halfnode}  & \texttt{figure\_digital\_corrected\_errors.py} & \texttt{digital\_corrected\_errors\_\{itm,otm\}} \\
Eq.~\eqref{eq:tail-expansion}, Appendix~\ref{app:central-tail} & \texttt{verify\_tail\_expansion.py} & \texttt{verify\_tail\_expansion\_output.txt} \\
\bottomrule
\end{tabular}

\smallskip
\begin{minipage}{\textwidth}
\footnotesize\emph{Note:} Tables are written to the \texttt{tables/} directory as CSV and Markdown files, with spreadsheet copies also generated. Figures are written to \texttt{figures\_paper/} in PDF and PNG formats, and numerical verification outputs are written to \texttt{scripts/}. Files ending in \texttt{itm} correspond to $K = 95$, while files ending in \texttt{otm} correspond to $K = 105$. Table~\ref{tab:oa-rms} reads \texttt{data/wand\_results.csv}, which is generated by \texttt{wand\_robustness\_data.py} before the RMS table is produced.
\end{minipage}
\end{table}

\subsection{Numerical precision}\label{oa:precision}

Tables~\ref{tab:phase-gap} and~\ref{tab:extrapolation} use 40-digit arithmetic through mpmath. Table~\ref{tab:phase-gap} fits the scaled errors $n\, e_n$ at step counts up to $n = 100{,}000$, while the Richardson extrapolation formulas in Table~\ref{tab:extrapolation} apply weights of order $n$; both amplify rounding errors by factors proportional to $n$. The additional precision prevents the cancellation errors that would otherwise contaminate the fitted coefficients and extrapolated prices. These outputs are designed to agree to their reported precision across different hardware and operating systems.

The remaining tables, figures, and numerical verification calculations use double-precision arithmetic. Their trailing digits may differ slightly across operating systems or numerical library implementations, although such differences do not materially affect the reported results. The committed numerical outputs were generated on Linux.

\subsection{Package layout}\label{oa:layout}

The numerical library is organized as the \texttt{gcrr} package under \texttt{src/gcrr}. Table~\ref{tab:oa-modules} summarizes the principal modules and their responsibilities.

\begin{table}[H]
\centering
\caption{\textbf{Modules of the GCRR Numerical Library (\texttt{src/gcrr}).}}
\label{tab:oa-modules}
\small
\begin{tabular}{@{}l p{0.74\textwidth}@{}}
\toprule
Module & Contents \\
\midrule
\texttt{schemes.py}        & Tree parameterizations: CRR, fixed-stretch GCRR, GCRR-XPC (\citeauthor{chung2007} \citeyear{chung2007}), GCRR-GC, \citet{tian1999}, \citet{joshi2009} \\
\texttt{pricer.py}         & Backward-induction pricer and the two-tail call price of Proposition~\ref{prop:pricing} \\
\texttt{diagnostics.py}    & Strike location in the terminal lattice: $\gamma_n$, $\Delta_n$ and the exercise threshold $m_n$ (Section~\ref{sec:gcrr-tree}) \\
\texttt{theory.py}         & Closed forms: $\rho_B$ and $\rho_S$ (Appendix~\ref{app:numeraire-probs}), $A_\eta$ (eq.~\eqref{eq:A-eta}), the phase gap (Corollary~\ref{cor:phase-gap}), digital coefficients (Appendix~\ref{app:digital-symmetry}) \\
\texttt{digital.py}        & Strict and half-node digital prices (Section~\ref{sec:digitals}) \\
\texttt{extrapolation.py}  & Same-phase and adjacent Richardson extrapolation, phase adjustment (Section~\ref{sec:extrapolation}) \\
\texttt{errors.py}         & Phase-separated errors and least-squares fits of the leading constant \\
\texttt{high\_precision.py} & 40-digit GCRR-GC and Black--Scholes call prices \\
\texttt{black\_scholes.py} & Black--Scholes call and digital prices \\
\texttt{plotting.py}       & Shared figure style \\
\bottomrule
\end{tabular}
\end{table}

%% file: references.bib
@article{black1973,
  author  = {Black, F. and Scholes, M.},
  title   = {The pricing of options and corporate liabilities},
  journal = {Journal of Political Economy},
  year    = {1973},
  volume  = {81},
  pages   = {637--654}
}

@article{brent2021,
  author  = {Brent, R. P.},
  title   = {Asymptotic approximation of central binomial coefficients with rigorous error bounds},
  journal = {Open Journal of Mathematical Sciences},
  year    = {2021},
  volume  = {5},
  pages   = {380--386},
  doi     = {10.30538/oms2021.0173}
}

@article{chang2007,
  author  = {Chang, L.-B. and Palmer, K.},
  title   = {Smooth convergence in the binomial model},
  journal = {Finance and Stochastics},
  year    = {2007},
  volume  = {11},
  pages   = {91--105}
}

@article{chung2007,
  author  = {Chung, S.-L. and Shih, P.-T.},
  title   = {Generalized {Cox--Ross--Rubinstein} binomial models},
  journal = {Management Science},
  year    = {2007},
  volume  = {53},
  pages   = {508--520}
}

@article{cox1979,
  author  = {Cox, J. C. and Ross, S. A. and Rubinstein, M.},
  title   = {Option pricing: {A} simplified approach},
  journal = {Journal of Financial Economics},
  year    = {1979},
  volume  = {7},
  pages   = {229--263}
}

@article{diener2004,
  author  = {Diener, F. and Diener, M.},
  title   = {Asymptotics of the price oscillations of a {European} call option in a tree model},
  journal = {Mathematical Finance},
  year    = {2004},
  volume  = {14},
  pages   = {271--293}
}

@article{heston2000,
  author  = {Heston, S. and Zhou, G.},
  title   = {On the rate of convergence of discrete-time contingent claims},
  journal = {Mathematical Finance},
  year    = {2000},
  volume  = {10},
  pages   = {53--75}
}

@article{joshi2009,
  author  = {Joshi, M. S.},
  title   = {Achieving smooth asymptotics for the prices of {European} options in binomial trees},
  journal = {Quantitative Finance},
  year    = {2009},
  volume  = {9},
  pages   = {171--176},
  doi     = {10.1080/14697680802624955}
}

@article{joshi2010,
  author  = {Joshi, M. S.},
  title   = {Achieving higher order convergence for the prices of {European} options in binomial trees},
  journal = {Mathematical Finance},
  year    = {2010},
  volume  = {20},
  pages   = {89--103}
}

@article{leisen1996,
  author  = {Leisen, D. P. J. and Reimer, M.},
  title   = {Binomial models for option valuation -- examining and improving convergence},
  journal = {Applied Mathematical Finance},
  year    = {1996},
  volume  = {3},
  pages   = {319--346}
}

@article{merton1973,
  author  = {Merton, R. C.},
  title   = {Theory of rational option pricing},
  journal = {Bell Journal of Economics and Management Science},
  year    = {1973},
  volume  = {4},
  pages   = {141--183}
}

@article{rendleman1979,
  author  = {Rendleman, Jr., R. J. and Bartter, B. J.},
  title   = {Two-state option pricing},
  journal = {Journal of Finance},
  year    = {1979},
  volume  = {34},
  pages   = {1093--1110}
}

@article{tian1999,
  author  = {Tian, Y.},
  title   = {A flexible binomial option pricing model},
  journal = {Journal of Futures Markets},
  year    = {1999},
  volume  = {19},
  pages   = {817--843}
}

@article{walsh2003,
  author  = {Walsh, J. B.},
  title   = {The rate of convergence of the binomial tree scheme},
  journal = {Finance and Stochastics},
  year    = {2003},
  volume  = {7},
  pages   = {337--361}
}

@article{widdicks2002,
  author  = {Widdicks, M. and Andricopoulos, A. D. and Newton, D. P. and Duck, P. W.},
  title   = {On the enhanced convergence of standard lattice methods for option pricing},
  journal = {Journal of Futures Markets},
  year    = {2002},
  volume  = {22},
  pages   = {315--338}
}
